\documentclass[%
 reprint,
 amsmath,amssymb,
 aps,
 prd,
]{revtex4-2}

\usepackage{CJK}
\usepackage{graphicx}
\graphicspath{{figures/}}
\usepackage{dcolumn}
\usepackage{bm}
\usepackage{subcaption} 
\usepackage{hyperref}

\begin{document}
\begin{CJK*}{UTF8}{gbsn}

\title{An Efficient Hierarchical Search Pipeline for Galactic Double White Dwarf Signals in Simulated TianQin Data}

\author{Chang Xu (徐畅)}
\author{Yi-Ming Hu (胡一鸣)}
\email{huyiming@sysu.edu.cn}

\affiliation{%
MOE Key Laboratory of TianQin Mission, TianQin Research Center for Gravitational Physics,
School of Physics and Astronomy, Frontiers Science Center for TianQin, CNSA Research
Center for Gravitational Waves, Sun Yat-sen University (Zhuhai Campus), Zhuhai 519082, China
}%

\date{\today}

\begin{abstract}
The large population of Galactic double white dwarf binaries expected in TianQin's millihertz band will produce a dense foreground that complicates the recovery of individual sources. To address this challenge, we develop and implement a two-stage hierarchical search pipeline. We evaluate the pipeline on one year of simulated TianQin data with continuous observations, stationary Gaussian instrumental noise, first-generation time-delay interferometry, and approximately $2.6\times10^7$ detached Galactic double white dwarf signals. The pipeline combines a joint-channel matched-filter statistic, an accelerated coarse-grid search, local parameter refinement, and iterative signal subtraction. Heterodyne down-sampling, fast detector-response generation, and metric-based template placement make a search over the nominal $0$--$10\,\mathrm{mHz}$ frequency band computationally feasible. The search completes in approximately 160 minutes of wall-clock time and consumes 98.4 core-hours. Using a foreground-inclusive detectability criterion, one-to-one catalog matching yields a reliability of 91.6\% and a completeness of 74.2\% for detectable injections. These results demonstrate that the pipeline can achieve high reliability and substantial source recovery across a broad frequency range at moderate computational cost under idealized conditions.
\end{abstract}
\maketitle
\end{CJK*}

\section{INTRODUCTION}
Ground-based interferometers have opened the high-frequency gravitational-wave window and detected a rapidly growing population of compact-binary mergers \cite{LIGOScientific:2018mvr,LIGOScientific:2020ibl,PhysRevX13041039}. At much lower frequencies, pulsar timing arrays have reported evidence for a stochastic gravitational-wave background in the nanohertz band \cite{NANOGrav:2023gor,Xu:2023wog}. Future space-borne missions, including TianQin, Taiji, and the Laser Interferometer Space Antenna (LISA), will extend gravitational-wave observations to the millihertz band \cite{TianQin:2015yph,amaro2017laser,LISA:2024hlh,10.1093/nsr/nwx116,doi:10.1142/S0217751X2050075X}.

Compact binaries are among the most common gravitational-wave sources \cite{Postnov:2014tza}. Depending on the types of compact objects involved, they can be classified into stellar-mass binary black holes, binary neutron stars, double white dwarfs (DWDs), and mixed systems such as black hole--neutron star and black hole--white dwarf binaries. In the Milky Way, DWDs constitute the most abundant compact-binary population, outnumbering other classes by approximately two orders of magnitude \cite{Nelemans:2001hp}. Population-synthesis studies predict a Galactic DWD population of order $10^7$--$10^8$ systems \cite{Nelemans:2000es,Nelemans:2001nr,Yu:2010fq,Lamberts:2019nyk,Wilhelm:2020qjc}.

In the sensitive frequency band of space-based gravitational wave detectors, numerous DWDs emit continuous gravitational waves. The detection of gravitational waves from DWDs will significantly enhance our understanding of stellar evolution and Galactic compact binary populations. In particular, mergers of two white dwarfs constitute the double-degenerate progenitor channel for Type Ia supernovae \cite{Maoz:2013hna}. Type Ia supernovae also serve as important standard candles in cosmology \cite{Barone-Nugent:2012esy}. Moreover, DWDs represent the end products of stellar binary evolution and may form interacting AM Canum Venaticorum (AM CVn) systems through mass transfer, providing a unique opportunity to study binary evolution, mass-transfer processes, tidal physics in short-period binaries, and the stellar population and structure of the Milky Way \cite{Marsh:2003rd,Fuller:2012ky,Breivik:2019lmt,DallOsso:2013uac,Benacquista:2005tm,Adams:2012qw,Korol:2018wep}.

Most DWD signals are concentrated in narrow low-frequency bands and are relatively weak, producing a confusion foreground \cite{Crowder:2004ca,Ruiter_2010,Liu:2023qap,Timpano:2005gm}.
Among these signals, only a small fraction with relatively high amplitudes can be individually resolved after sufficiently long observations \cite{Huang:2020rjf}. One of the primary challenges in space-based gravitational-wave data analysis is therefore to extract DWD signals buried in a dense foreground and instrumental noise while maintaining an acceptable computational cost and a low false-alarm rate \cite{Littenberg:2011zg,Lu:2022ywf}.

Various data challenges have been initiated to advance data-processing algorithms for space-based gravitational-wave missions. These include the Mock LISA Data Challenges (MLDC, 2006--2010) \cite{MockLISADataChallengeTaskForce:2007iof,MockLISADataChallengeTaskForce:2009wir,Babak:2008aa,Arnaud:2007vr,arnaud2007overview,Arnaud:2006gm}, the ongoing LISA Data Challenges (LDC, since 2019) \cite{Baghi:2022ucj}, and the Taiji Data Challenge (TDC, 2023) \cite{Ren:2023yec}. Second-generation time-delay interferometry (TDI) has been applied in some of these datasets, for example in the TDC and the Yorsh stellar-mass black-hole-binary dataset for the LDC \cite{Ren:2023yec,Servignat:2025Yorsh}. Since a standardized data challenge for TianQin is currently unavailable, this paper combines the Galactic DWD catalog of Korol \textit{et al.} \cite{Korol:2017qcx} with the TianQin response and first-generation TDI to produce simulated data containing the Galactic foreground. This provides a controlled setting for evaluating the computational cost and source-recovery performance of DWD searches.

A variety of algorithms have been applied to the detection of DWD signals, most of which are based on matched filtering. This technique calculates a detection statistic from the data and a waveform template and is optimal for detecting an individual signal in stationary Gaussian noise \cite{woodward2014probability}. Common frameworks for constructing detection statistics include the $\mathcal{F}$-statistic \cite{Jaranowski:1998qm,Covas:2022mqo}, the Hough transform \cite{Hough:1959qva,hough1962method,Antonucci:2008jp}, and the 5-vector method \cite{astone2010method}, with the $\mathcal{F}$-statistic being the most prevalent in the field.

Template-bank searches evaluate the detection statistic over a discrete covering of parameter space. Metric-based regular banks have been developed for compact-binary and continuous-wave searches \cite{Allen:2005fk,Babak:2006ty,Astone:2010ct,Pisarski:2013dj,Wette:2014tca}, and have also been used in staged LISA searches \cite{Brown:2007se,Blaut:2009zz}. Randomly sampled banks provide a distinct alternative to regular lattice placement \cite{Tenorio:2024jgc,Lu:2022ywf}.

Other searches concentrate computations in likelihood-favored regions. Bayesian approaches include Markov-chain Monte Carlo (MCMC) methods, the blocked-annealed Metropolis--Hastings algorithm, transdimensional global fits, and MCMC or nested-sampling candidate follow-up \cite{Cornish:2005qw,Crowder:2006eu,Crowder:2007ft,Littenberg:2011zg,Lackeos:2023eub,covas2024new}. Heuristic optimizers form a separate class: particle swarm optimization (PSO) is used in several Galactic-binary pipelines \cite{Zhang:2021htc,Lu:2022ywf,Gao:2023oen,Gao:2025bxg,Zhang:2025vya}, whereas the search of \citet{Blaut:2009si} combines a constrained grid with a Nelder--Mead fine search. Hybrid pipelines can therefore combine a template-bank stage with MCMC, PSO, or simplex refinement, depending on the inference task \cite{Brown:2007se,Blaut:2009si,Lu:2022ywf}.

Two distinct modulations shape TianQin's response. As in LISA, heliocentric orbital motion produces annual Doppler frequency modulation. In addition, TianQin's rapid geocentric rotation, with a period of 3.64 days, produces amplitude modulation. Together, these modulations spread each source's power over multiple frequency components, increasing spectral overlap in a dense DWD population. A global search is important for enabling unbiased population inference, robust tests of gravity, and reliable astrophysical conclusions, but it requires repeated waveform evaluations and likelihood calculations across a large parameter space. Because Galactic DWDs are expected to be the most numerous class of sources in the TianQin band, the runtime of each DWD search batch must therefore be reduced as much as possible. In this work, we develop and implement a hierarchical search pipeline for Galactic DWD signals in simulated TianQin data. The pipeline combines zero-padded fast Fourier transform (FFT) evaluation of the $\mathcal F$-statistic with metric-based template placement and a local-optimization follow-up stage. We improve computational efficiency through heterodyne down-sampling and fast waveform generation based on a slow--fast decomposition of the detector response. The resulting pipeline can efficiently analyze data sets containing tens of millions of simulated Galactic binaries and iteratively identify resolvable sources through signal subtraction.

The paper is organized as follows. In \ref{section:BACKGROUND} we present the detector configuration of TianQin and the signal model for Galactic DWD binaries, and derive the corresponding TDI response and $\mathcal F$-statistic formulation. In \ref{section:Search Configuration} we describe the simulated dataset and the fast waveform generation method adopted in this work. In \ref{section:SEARCH STRATEGY}, we introduce the hierarchical search strategy, including the coarse grid search and the fine follow-up procedure with iterative subtraction. In \ref{section:RESULT}, the search results and parameter-recovery performance are reported. Finally, \ref{section:CONCLUSION} summarizes our conclusions.

\section{BACKGROUND}
\label{section:BACKGROUND}
\subsection{Overview of TianQin}
\label{section:Overview of TianQin}

TianQin consists of three satellites in geocentric orbits with an orbital radius of approximately $10^5\,\mathrm{km}$, forming an equilateral triangular constellation \cite{Li:2024rnk}.
We employ an analytical model for the TianQin orbit in the Solar System Barycentric (SSB) frame \cite{Hu:2018yqb}. The orbital motion can be decomposed into the geocentric motion of the TianQin satellites and the heliocentric motion of the Earth. The motion of the Earth's center in the SSB coordinate system is given by Equation \ref{eq:earth center} \cite{Li:2023szq}:

\begin{widetext}
\begin{eqnarray}
    X(t)&=&R[\cos(\alpha-\beta_\oplus)-e(1+\sin^2(\alpha-\beta_\oplus))-\frac{3}{2}e^2\cos(\alpha-\beta_\oplus)\sin^2(\alpha-\beta_\oplus)],\nonumber\\
Y(t)&=&R[\sin(\alpha-\beta_\oplus)+e\sin(\alpha-\beta_\oplus)\cos(\alpha-\beta_\oplus)+\frac{1}{2}e^2(1-3\sin(\alpha-\beta_\oplus)\sin^2(\alpha-\beta_\oplus))],\nonumber\\
Z(t)&=&0,
    \label{eq:earth center}
\end{eqnarray}
\end{widetext}

Here, $R$ is the mean Earth--Sun distance and $\alpha = 2\pi f_m t + \kappa_0$, where $f_m \approx 3.14 \times 10^{-8}\,\mathrm{Hz}$ is the orbital modulation frequency and $\kappa_0$ is the mean ecliptic longitude measured from the vernal equinox at $t=0$. The constant $\beta_\oplus$ is the angle from the vernal equinox to perihelion, and $e$ is the eccentricity of the Earth's heliocentric orbit. The motion of the three TianQin satellites relative to the Earth's center is given by:
\begin{eqnarray}
    x_n&=&\frac{L}{\sqrt 3}[\sin\beta_s\cos\lambda_s\sin\alpha_n+\sin\lambda_s\cos\alpha_n],\nonumber\\
y_n&=&\frac{L}{\sqrt 3}[\sin\beta_s\sin\lambda_s\sin\alpha_n-\cos\lambda_s\cos\alpha_n],\\
z_n&=&-\frac{L}{\sqrt 3}\cos\beta_s\sin\alpha_n,\nonumber
    \label{eq:tianqin earth center}
\end{eqnarray}

Here, $L$ is the arm length of TianQin, and $\alpha_n = 2\pi f_{\rm TQ} t + \kappa_n$ represents the orbital phase of the $n$-th satellite. Its initial phase is $\kappa_n = \frac{2}{3}\pi(n-1) + \lambda_0$, where $\lambda_0$ is the initial phase of the first satellite at $t=0$. The satellite orbital frequency is $f_{\rm TQ}=1/(3.64\,\mathrm{days})$, corresponding to approximately $3.18\times10^{-6}\,\mathrm{Hz}$. The detector plane consistently points toward the DWD system RX J0806.3+1527, with ecliptic coordinates $\lambda_s = 2.103$ and $\beta_s = -0.082$ radians.

Because TianQin's orbital plane is approximately fixed, the three satellites experience changing illumination and may pass through the Moon's shadow as the constellation accompanies the Earth around the Sun, affecting the thermal environment of the payload. To maintain stable operation, TianQin adopts a ``3+3'' observation scheme: three months of science operations followed by three months of standby and thermal adjustment \cite{Ye:2020tze,Ye:2019txh}. The resulting periodic data gaps are not included in the present analysis; instead, we assume one year of continuous observations.

\subsection{Waveform}
\label{section:Waveform}
In the source frame, the two polarizations of the gravitational wave signal emitted by a DWD binary system in a circular orbit can be expressed as:
\begin{eqnarray}
    h_+(t)&=&\mathcal A(1+\cos^2\iota)\cos(\Phi(t)),\nonumber\\
    h_\times(t)&=&2\mathcal A\cos\iota\sin(\Phi(t)),
    \label{eq:Amp}
\end{eqnarray}

Let $f_0\equiv f(t=0)$ denote the source reference frequency at the beginning of the observation. The strain amplitude $\mathcal A=\frac{2(G\mathcal M)^{5/3}}{c^4d}(\pi f_0)^{2/3}$ depends on the luminosity distance $d$ and the chirp mass $\mathcal M=\frac{(m_1m_2)^{3/5}}{(m_1+m_2)^{1/5}}$. Here, $G$ is the gravitational constant, $c$ is the speed of light, $m_1$ and $m_2$ are the component masses, and $\iota$ is the orbital inclination of the binary.

The merger timescale of a DWD binary is typically sufficiently long that its gravitational waveform can be approximated as quasi-monochromatic. The phase $\Phi(t)$ can therefore be expanded to third order in time:
\begin{eqnarray}
    \Phi(t)=2\pi f_0t+\pi \dot f t^2+ \frac{\pi \ddot f}{3}t^3+\phi_0,
    \label{eq:phaseofsource}
\end{eqnarray}

For a point-mass binary evolving in vacuum under gravitational-wave radiation reaction, the frequency derivatives satisfy
\begin{eqnarray}
    \ddot f=\frac{11}{3}\frac{\dot f^2}{f_0},
    \label{eq:fddot}
\end{eqnarray}

Equation \ref{eq:fddot} does not generally hold when matter interactions, such as mass transfer between the two white dwarfs, contribute to the orbital evolution. For simplicity, the present work considers only systems whose frequency evolution is adequately described by Equation \ref{eq:fddot}.

Therefore, a DWD signal is described by eight parameters: reference frequency $f_0$, first frequency derivative $\dot f$, strain amplitude $\mathcal A$, orbital inclination $\iota$, initial phase $\phi_0$, polarization angle $\psi$, ecliptic longitude $\lambda$, and ecliptic latitude $\beta$. The parameters $f_0$, $\dot f$, $\lambda$, and $\beta$ are referred to as intrinsic parameters because they directly influence the phase evolution of the observed gravitational-wave signal. The remaining parameters $\mathcal A$, $\iota$, $\phi_0$, and $\psi$ are termed extrinsic parameters.

\subsection{TianQin Response}
In this section, we describe the response of TianQin to a quasi-monochromatic gravitational wave.

\subsubsection{Single-arm response}
\begin{figure}[htbp]
    \centering
    \includegraphics[width=1\linewidth]{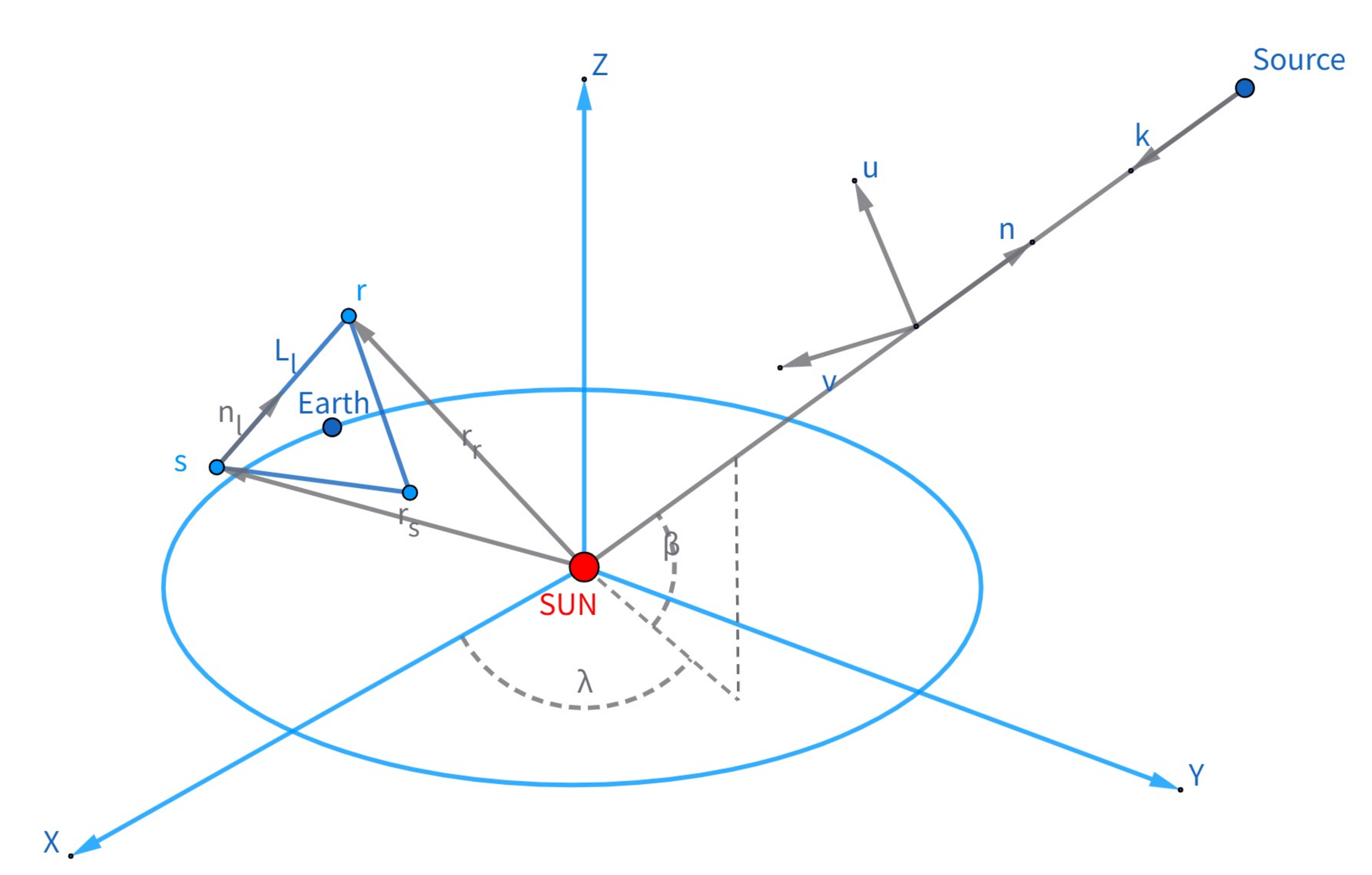}
    \caption{Coordinate convention in the SSB frame.}
    \label{fig:SSB}
\end{figure}

Consider a one-way laser link $l$ from the emitting satellite $S_s$ to the receiving satellite $S_r$. Let $L_l$ be the link length, $n_l^a$ the unit vector pointing from $S_s$ to $S_r$, and $r_s^a$ and $r_r^a$ the satellite positions. A plane gravitational wave with metric perturbation $h_{ab}$ propagates along the unit vector $k_a$, as illustrated in Figure \ref{fig:SSB}. Using the Einstein summation convention for repeated spatial tensor indices $a$, $b$, and $c$, the fractional-frequency response measured at $S_r$ is

\begin{eqnarray}
    y_{slr}(t)=\frac{n^a_ln^b_l}{2\left(1-k_an^a_l\right)}\left[h_{ab}\left(t-\frac{k_cr_s^c}{c}-\frac{L_l}{c}\right)\right.\nonumber\\
    \left.-h_{ab}\left(t-\frac{k_cr_r^c}{c}\right)\right],
    \label{eq:SRTDR}
\end{eqnarray}

Here, $s$, $l$, and $r$ label the emitting satellite, laser link, and receiving satellite, respectively. We evaluate Equation \ref{eq:SRTDR} in the Solar System Barycentric (SSB) frame using the convention shown in Figure \ref{fig:SSB}.

For a quasi-monochromatic DWD signal, substituting the SSB-frame polarization tensors into Equation \ref{eq:SRTDR} gives
\begin{eqnarray}
    y_{slr}(t)&=&-\frac{i\omega L_l}{2c}e^{i\Phi \left(t-\frac{k_ar_r^a}{c}\right)}\left(A_+F^+_{l}-iA_\times F^\times_{l}\right)\mathcal T_l,\nonumber\\
    u_a&=&\left(\sin\lambda,-\cos\lambda,0\right),\nonumber\\
    v_a&=&\left(-\sin\beta \cos\lambda,-\sin\beta \sin\lambda,\cos\beta\right),\nonumber\\
    k_a&=&\left(-\cos\lambda\cos\beta,-\cos\beta\sin\lambda,-\sin\beta\right),
    \label{eq:SRFDR}
\end{eqnarray}

where $i$ is the imaginary unit, $\omega=2\pi f_0$, $A_+=\mathcal A\left(1+\cos^2\iota\right)$, and $A_\times=2\mathcal A\cos\iota$. The vectors $u_a$ and $v_a$ form an orthonormal polarization basis transverse to $k_a$. The remaining quantities are
\begin{eqnarray}
    \mathcal T_l\left(\omega,t,k_a\right)&=&e^{-\frac{i\omega L_l}{2c}\left(1-k_an^a_l\right)}\mathrm{sinc}\left[\frac{\omega L_l}{2c}\left(1-k_an^a_l\right)\right],\nonumber\\
    F^+_{l}&=&n^a_ln^b_le^+_{ab},\qquad F^\times_{l}=n^a_ln^b_le^\times_{ab},\nonumber\\
    e_{ab}^+&=&\epsilon^+_{ab}\cos\left(2\psi\right)+\epsilon^\times_{ab}\sin\left(2\psi\right),\nonumber\\
    e_{ab}^\times&=&-\epsilon^+_{ab}\sin\left(2\psi\right)+\epsilon^\times_{ab}\cos\left(2\psi\right),\nonumber\\
    \epsilon^+_{ab}&=&u_au_b-v_av_b,\qquad
    \epsilon^\times_{ab}=u_av_b+v_au_b,
    \label{eq:Trans}
\end{eqnarray}

Here, $F_l^{+}$ and $F_l^{\times}$ are the link antenna-pattern functions, $\epsilon_{ab}^{+}$ and $\epsilon_{ab}^{\times}$ are the unrotated polarization-basis tensors, and $e_{ab}^{+}$ and $e_{ab}^{\times}$ are obtained by rotating this basis through the polarization angle $\psi$. The function $\mathcal T_l$ is the finite-arm transfer function, with $\mathrm{sinc}(x)=\sin(x)/x$; its low-frequency limit is $\mathcal T_l\rightarrow1$.

Defining four intrinsic basis functions $h_\mu^{slr}$ and four extrinsic amplitude coefficients $\mathcal A^\mu$ as given below, substitution of Equation \ref{eq:Trans} into Equation \ref{eq:SRFDR} yields
\begin{eqnarray}
    y_{slr}(t)=\mathcal A^\mu h_\mu^{slr}(t),
    \label{eq:SingleIandE}
\end{eqnarray}

where repeated $\mu$ is summed from 1 to 4. The polarization-basis contractions for the link $l:s\rightarrow r$ are $d_{sr}^+=n_l^a n_l^b\epsilon_{ab}^+$ and $d_{sr}^\times=n_l^a n_l^b\epsilon_{ab}^\times$:
\begin{eqnarray}
    h_l^1 &=&-\frac{i\omega L_l}{2c}e^{i\Phi (t-\frac{k_ar_r^a}{c})-i\phi_0} \mathcal T_l(\omega,t,k_a)d_{sr}^+,\nonumber\\
    h_l^2&=&-\frac{i\omega L_l}{2c}e^{i\Phi (t-\frac{k_ar_r^a}{c})-i\phi_0} \mathcal T_l(\omega,t,k_a)d_{sr}^\times,\nonumber\\
    h_l^3&=&-\frac{\omega L_l}{2c}e^{i\Phi (t-\frac{k_ar_r^a}{c})-i\phi_0} \mathcal T_l(\omega,t,k_a)d_{sr}^+,\nonumber\\
    h_l^4 &=& -\frac{\omega L_l}{2c}e^{i\Phi (t-\frac{k_ar_r^a}{c})-i\phi_0} \mathcal T_l(\omega,t,k_a)d_{sr}^\times,
    \label{eq:SingleI}
\end{eqnarray}

and:
\begin{eqnarray}
    \mathcal A^1&=&A_+\cos2\psi \cos\phi_0-A_\times \sin2\psi \sin\phi_0,\nonumber\\
\mathcal A^2&=&A_+\sin2\psi \cos\phi_0+A_\times \cos2\psi \sin\phi_0,\nonumber\\
\mathcal A^3&=&-A_+\cos2\psi \sin\phi_0-A_\times \sin2\psi \cos\phi_0,\nonumber\\
\mathcal A^4&=&-A_+\sin2\psi \sin\phi_0+A_\times \cos2\psi \cos\phi_0,
    \label{eq:SingleE}
\end{eqnarray}

Equation \ref{eq:SingleI} depends on the four intrinsic parameters, whereas Equation \ref{eq:SingleE} contains the four extrinsic parameters. This factorization of the single-arm response enables an efficient $\mathcal F$-statistic search for DWD signals, as derived in Section~\ref{section:F statistic}.

\subsubsection{Noise model}
We model the instrumental noise as ideal, stationary Gaussian noise so that it can be generated directly in the frequency domain from a theoretical power spectral density (PSD). The fractional-frequency amplitude spectral densities of the optical metrology system (OMS) noise and test-mass acceleration noise are \cite{Li:2023szq}:
\begin{eqnarray}
    \sqrt{S^{\mathrm{oms}}_{\delta \nu/\nu}}&=&\sqrt S_x\frac{2\pi f}{c},\nonumber\\
    \sqrt{S^{\mathrm{acc}}_{\delta \nu/\nu}}&=&\frac{\sqrt S_a}{2\pi fc}\sqrt{1+\frac{0.1\,\mathrm{mHz}}{f}},
    \label{eq:noise parameters}
\end{eqnarray}

Here, $\delta\nu/\nu$ is the fractional laser-frequency fluctuation, and $S_x$ and $S_a$ are the displacement-noise and acceleration-noise PSDs, with $\sqrt{S_x}=1\,\mathrm{pm}\,\mathrm{Hz}^{-1/2}$ and $\sqrt{S_a}=10^{-15}\,\mathrm{m\,s}^{-2}\,\mathrm{Hz}^{-1/2}$.

\subsubsection{Time Delay Interferometry}

For a space-based gravitational-wave detector, the laser links between the three satellites cannot always be equal. Consequently, the data retain a significant level of laser frequency noise, and successful suppression of this noise is crucial for gravitational-wave detection \cite{TL2TDI,TQ2TDI}.

Early proposals established the concept of a space-based laser gravitational-wave interferometer \cite{TDI0}. Time-delay interferometry (TDI) subsequently provided a way to suppress laser frequency noise by constructing virtual equal-arm observables from specific time-delayed combinations of inter-spacecraft measurements \cite{TDI1,TDI2,TDI3,TDI4,TDI5,TDI6}. First-generation TDI cancels laser frequency noise for unequal but static arms; time-dependent light-travel times require a treatment such as second-generation TDI \cite{TDI5}. The simulation and expressions below adopt the additional idealization of a common, constant arm length $L$. Let $d_{ij}$ denote the one-way fractional-frequency measurement transmitted from satellite $i$ and received at satellite $j$. The resulting equal-arm expression for the first-generation TDI-$X$ channel is \cite{Otto:2015erp}:
\begin{eqnarray}
    X(t)&=&d_{12}\left(t-\frac{3L}{c}\right)+d_{21}\left(t-\frac{2L}{c}\right)\nonumber\\
    &&+d_{13}\left(t-\frac{L}{c}\right)+d_{31}\left(t\right)\nonumber\\
    &&-d_{13}\left(t-\frac{3L}{c}\right)-d_{31}\left(t-\frac{2L}{c}\right)\nonumber\\
    &&-d_{12}\left(t-\frac{L}{c}\right)-d_{21}\left(t\right),
    \label{eq:tdTDIX}
\end{eqnarray}

The $Y$- and $Z$-channel expressions are obtained by cyclically permuting the indices of the $X$ combination. Under the equal-arm and symmetric link-noise assumptions adopted here, the standard $A$, $E$, and $T$ combinations diagonalize the $XYZ$ noise covariance:
\begin{eqnarray}
    A=\frac{Z-X}{\sqrt{2}},E=\frac{X-2Y+Z}{\sqrt{6}},T=\frac{X+Y+Z}{\sqrt{3}},
    \label{eq:tdAET}
\end{eqnarray}

For unequal arms or asymmetric link noises, this fixed transformation does not in general yield exactly uncorrelated channels. A corresponding analysis must retain the full channel noise covariance or use an appropriate noise-diagonalizing basis.

The corresponding $A$- and $E$-channel instrumental-noise PSDs are obtained by propagating the link noises in Equation~\eqref{eq:noise parameters} through the first-generation TDI combinations in Equations~\eqref{eq:tdTDIX}--\eqref{eq:tdAET}, following \citet{Li:2023szq}.

\begin{figure}[htbp]
    \centering
    \includegraphics[width=1\linewidth]{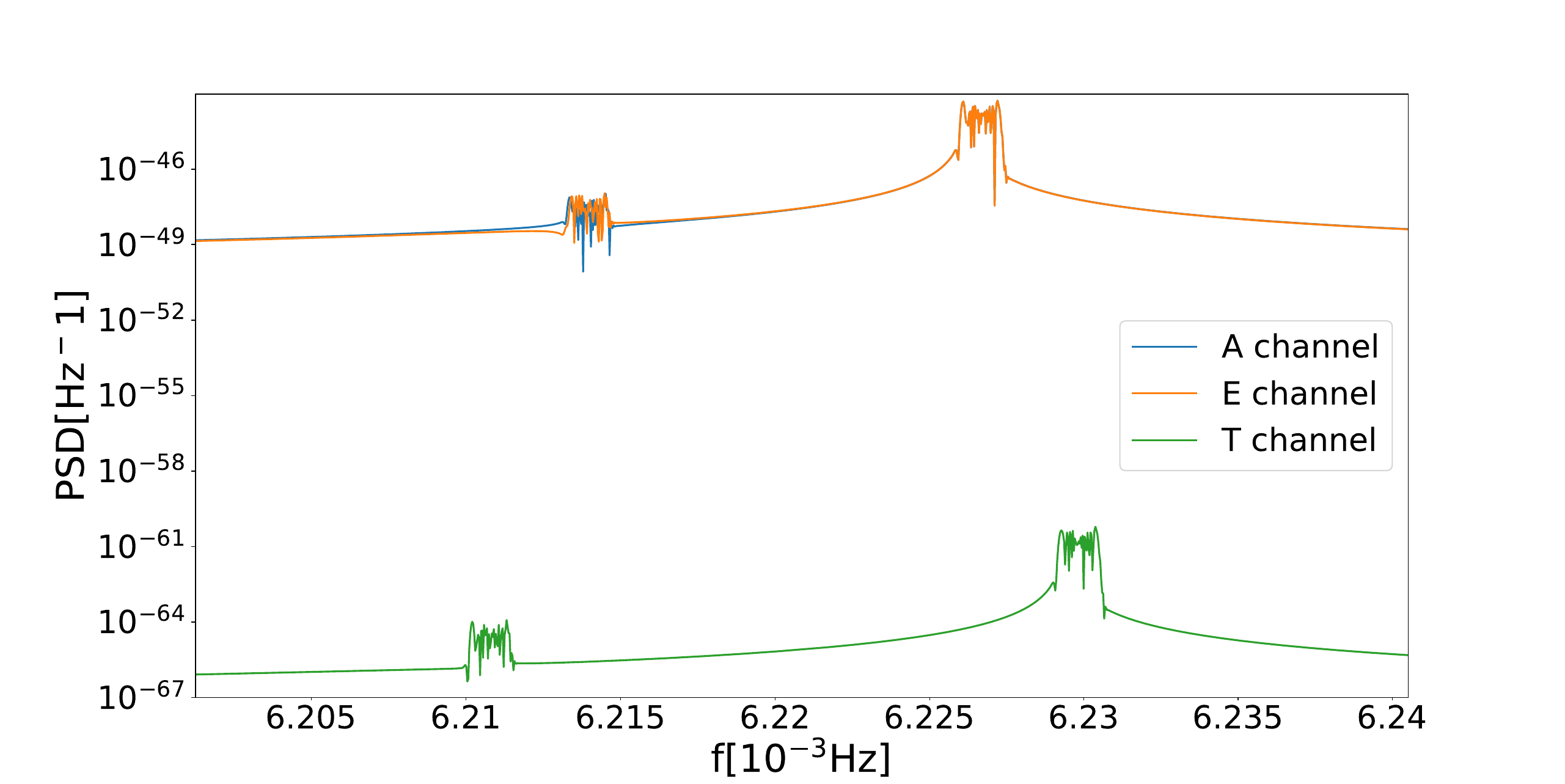}
    \caption{\raggedright PSDs of the TianQin $AET$-channel response waveforms for a DWD system over a one-year observation period. Amplitude modulation from TianQin's 3.64-day geocentric rotation produces the two main peaks near $f_0\pm2f_{\rm TQ}$; the sideband structure around each peak is produced by annual Doppler frequency modulation from the Earth's heliocentric motion.}
    \label{fig:AETdata}
\end{figure}

Under the $AET$ combination, owing to the low frequencies of DWD gravitational waves, the $T$ channel is essentially a noise-only channel, while the $A$ and $E$ channels have signal-to-noise ratios (SNRs) nearly identical to that of the $X$ channel. Figure \ref{fig:AETdata} shows the PSDs of the TianQin $AET$-channel response waveforms for a DWD system over a one-year observation period. Amplitude modulation from the constellation's 3.64-day rotation within its approximately fixed plane produces the two main peaks near $f_0\pm2f_{\rm TQ}$, where $f_0$ is the source reference frequency defined above. Annual Doppler frequency modulation from the Earth's heliocentric motion produces the sideband structure around each peak.

\subsection{$\mathcal F$-statistic}
\label{section:F statistic}

The $\mathcal F$-statistic is a matched-filtering algorithm developed for gravitational-wave detection and was introduced by \citet{Jaranowski:1998qm}.

Using Equations \ref{eq:SingleI} and \ref{eq:SingleE}, we factor the single-arm response of the detector to a DWD gravitational-wave signal into the form given by Equation \ref{eq:SingleIandE}. Since TDI combinations are linear combinations of the single-arm responses from different satellites, the signal response in any TDI channel can consequently be expressed as:
\begin{eqnarray}
    h(t)=\sum_{\mu=1}^4\mathcal A^\mu h_\mu(t;\theta),
    \label{eq:fitFs}
\end{eqnarray}

Here, $\theta=(f_0,\dot f,\lambda,\beta)$ is the intrinsic-parameter vector, $h_\mu(t;\theta)$ are the four intrinsic basis functions in the selected TDI channel, and repeated amplitude indices are summed from 1 to 4.

For two real time series $a(t)$ and $b(t)$ in a single TDI channel, we define the noise-weighted inner product as
\begin{eqnarray}
    (a|b)=4\,\mathrm{Re}\int_0^\infty
    \frac{\tilde a(f)\tilde b^*(f)}{S_n(f)}\,\mathrm{d}f,
    \label{eq:innerproduct}
\end{eqnarray}
where tildes denote Fourier transforms, the asterisk denotes complex conjugation, and $S_n(f)$ is the one-sided noise PSD of that channel. For statistically independent channels, the joint inner product is the sum of the channel-wise inner products. The optimal signal-to-noise ratio is $\mathrm{SNR}=\sqrt{(h|h)}$.

In the numerical implementation, the near-monochromatic character of a DWD signal allows its PSD to be treated as constant over the narrow signal bandwidth, $S_n(f)\simeq S_n(f_0)$. Parseval's theorem then converts the frequency-domain inner product to a time-domain calculation,
\begin{equation*}
 (a|b)\simeq \frac{2}{S_n(f_0)}\int_0^T a(t)b(t)\,\mathrm{d}t
 \simeq \frac{2\Delta t}{S_n(f_0)}\sum_n a(t_n)b(t_n),
\end{equation*}
where $t_n$ are the sampling times and $\Delta t$ is the sampling interval.

The form of $\mathcal A^\mu$ remains the same as in Equation \ref{eq:SingleE}, but $h_\mu$ varies with the TDI channel. For measured data $d$, substituting Equation \ref{eq:fitFs} into the log-likelihood ratio $\ln\Lambda=(d|h)-\frac{1}{2}(h|h)$ yields
\begin{eqnarray}
    \ln\Lambda&=&(d|\mathcal A^\mu h_\mu(t;\theta))-\frac{1}{2}(\mathcal A^\mu h_\mu(t;\theta)|\mathcal A^\nu h_\nu(t;\theta))\nonumber\\
    &=&\mathcal A^\mu x_\mu-\frac{1}{2}\mathcal A^\mu\mathcal M_{\mu\nu}\mathcal A^\nu\\
    x_\mu(\theta)&=&(d|h_\mu(t;\theta)),\quad\mathcal M_{\mu\nu}=(h_\mu(t;\theta)|h_\nu(t;\theta))
    \label{eq:getF1}
\end{eqnarray}

For the unknown extrinsic amplitudes, the log likelihood ratio can be maximized analytically. The resulting statistic, which depends only on the intrinsic parameters, is the $\mathcal{F}$-statistic:
\begin{eqnarray}
    \mathcal F(d;\theta)=\frac{1}{2}x_{\mu}\mathcal M^{\mu\nu}x_\nu,
    \label{eq:F}
\end{eqnarray}

Here, $\mathcal M^{\mu\nu}$ denotes the inverse of $\mathcal M_{\mu\nu}$. The estimators for the extrinsic amplitudes are then given by:
\begin{eqnarray}
    \widehat{\mathcal A}^{\mu}=\mathcal M^{\mu\nu}x_\nu,
    \label{eq:FA}
\end{eqnarray}

If the template matches a signal present in the data, and assuming the data contain stationary Gaussian noise with no other interfering signals, the $2\mathcal F$-statistic follows a non-central $\chi^2$ distribution with four degrees of freedom and a non-centrality parameter equal to the squared signal SNR \cite{Prix:2006wm}.

Computing the $\mathcal F$-statistic requires inversion of the matrix $\mathcal M_{\mu\nu}$. Because TianQin's orbital plane has an approximately fixed orientation, $\mathcal M_{\mu\nu}$ becomes singular for source directions lying in this plane, causing the $\mathcal F$-statistic to diverge. Such ill-conditioned points can therefore produce artificially large statistic values even when no signal is present. In our search, we evaluate the condition number of $\mathcal M_{\mu\nu}$ before computing the $\mathcal F$-statistic and adopt $10^5$ as a numerical exclusion threshold: parameter-space points with condition numbers above this value are skipped. This threshold is a practical criterion adopted for the present implementation rather than a universal bound.

\begin{figure}[htbp]
    \centering
    \includegraphics[width=1.\linewidth]{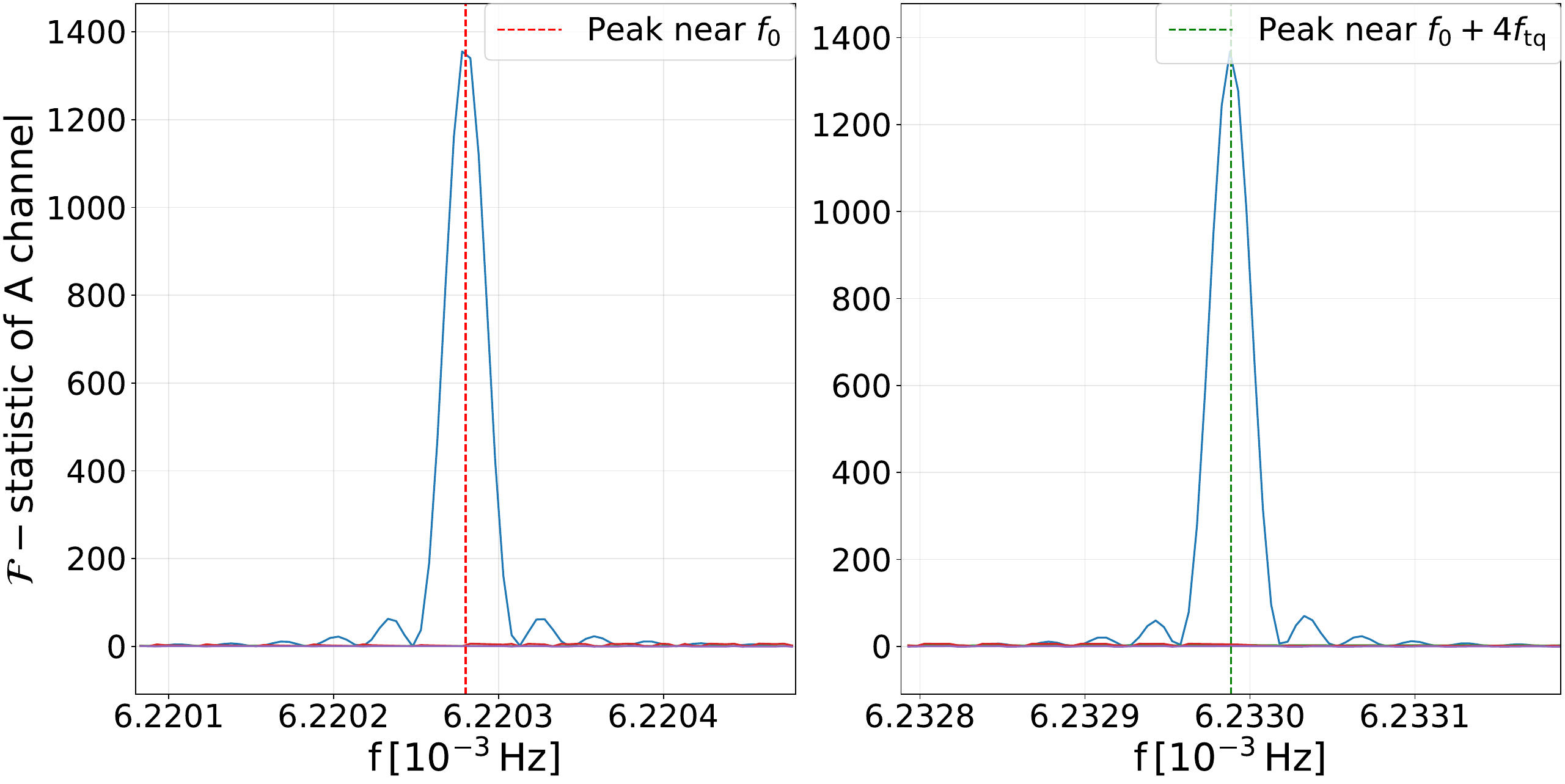}
    \caption{\raggedright The variation of the $\mathcal F$-statistic with frequency for a DWD gravitational wave signal in TianQin $A$ channel. Besides the primary peak at the true frequency $f_0$, a secondary peak appears at $f_0+4f_{\rm TQ}$.}
    \label{fig:FA}
\end{figure}

Figure \ref{fig:FA} shows the $A$-channel $\mathcal F$-statistic for a DWD signal. Besides the primary maximum at $f_0$, a secondary maximum appears at $f_0+4f_{\rm TQ}$. This structure follows from cross-correlating the signal and template sidebands at $f_0\pm2f_{\rm TQ}$ described in Figure~\ref{fig:AETdata}: the sidebands align at template offsets of $0$ or $\pm4f_{\rm TQ}$. A single signal can therefore generate multiple statistic peaks, yielding duplicate frequency candidates that may overlap with peaks from other sources and make single-channel detection more difficult.

The single-channel degeneracy motivates combining the two signal-sensitive channels coherently. Under the ideal-noise assumption, the noise in the $A$ and $E$ channels is uncorrelated. For each channel $I\in\{A,E\}$, define $x_\mu^I=(d_I|h_\mu^I)_I$ and $\mathcal M_{\mu\nu}^I=(h_\mu^I|h_\nu^I)_I$, where the subscript denotes the channel-specific inner product. The joint log likelihood is the sum of the two channel contributions, so the joint $AE$ $\mathcal F$-statistic is
\begin{eqnarray}
    2\mathcal F(d;\theta)&=&(x_\mu^A+x_\mu^E)
    (\mathcal M^A+\mathcal M^E)^{\mu\nu}
    (x_\nu^A+x_\nu^E),
    \label{eq:AEF}
\end{eqnarray}

\begin{figure}[htbp]
    \centering
    \includegraphics[width=1\linewidth]{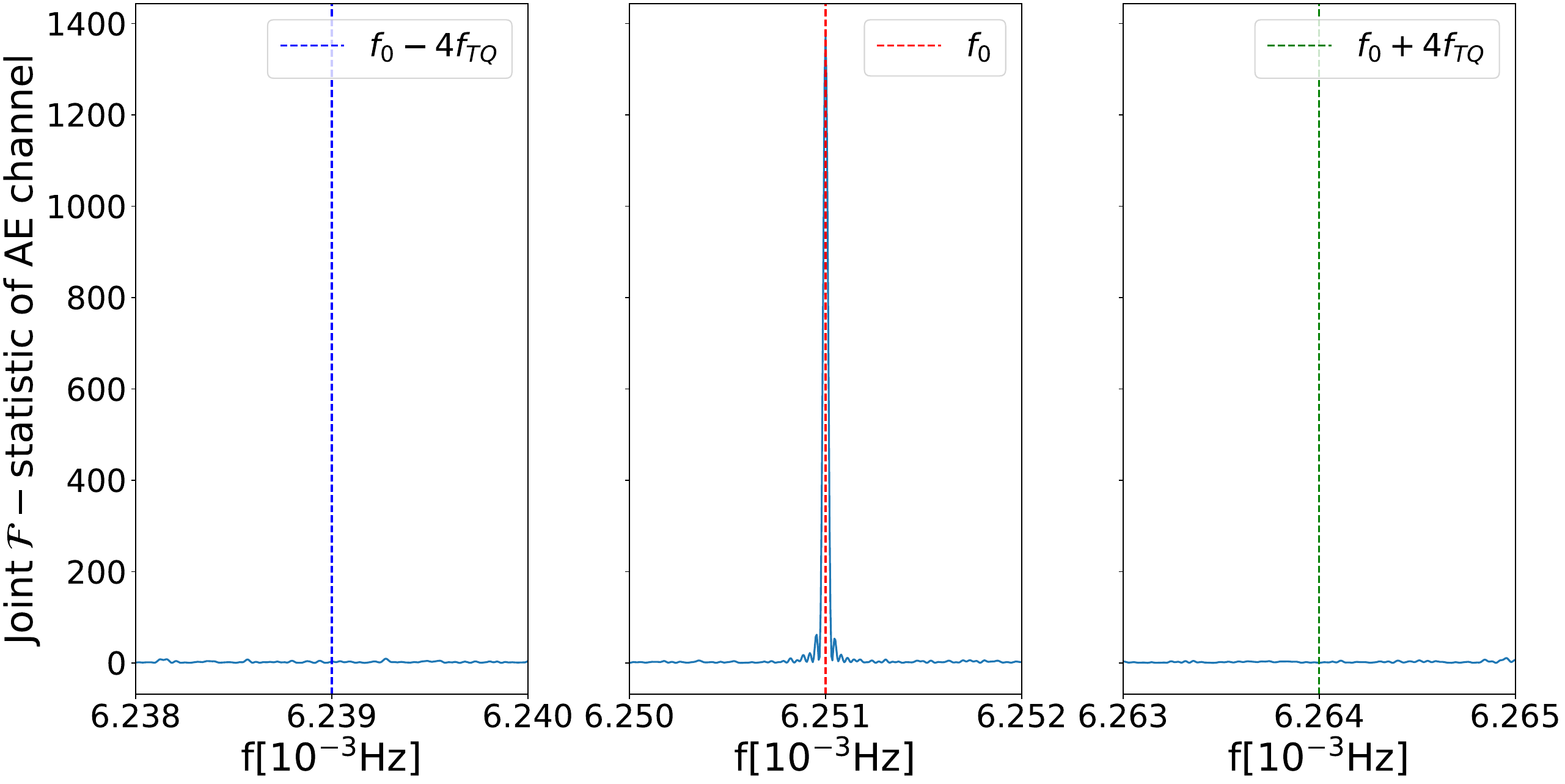}
    \caption{\raggedright Joint $AE$ $\mathcal F$-statistic for a DWD signal. From left to right, the panels show frequency intervals around $f_0-4f_{\rm TQ}$, $f_0$, and $f_0+4f_{\rm TQ}$. The true-frequency peak is prominent, while no comparable peaks appear in the two offset intervals.}
    \label{fig:FAE}
\end{figure}

Figure \ref{fig:FAE} shows the joint statistic in three frequency intervals centered on $f_0-4f_{\rm TQ}$, $f_0$, and $f_0+4f_{\rm TQ}$. A prominent peak appears at the true frequency $f_0$, with no comparable peaks in the two offset intervals. In this example, coherently combining the $A$ and $E$ channels suppresses the secondary frequency maxima that complicate single-channel detection.

Throughout the remainder of this paper, source SNRs used to define the detectable injected population are evaluated with respect to a theoretical total PSD that includes both instrumental noise and the unresolved Galactic foreground. At high frequencies, however, few binaries contribute within each frequency interval, so the foreground cannot be accurately approximated as Gaussian noise. We denote the corresponding $A$-channel SNR by $\mathrm{SNR}_A$ and the joint $AE$-channel value by $\mathrm{SNR}_{AE}$. For independent $A$ and $E$ channels, $\mathrm{SNR}_{AE}^2=\mathrm{SNR}_A^2+\mathrm{SNR}_E^2$; because the two single-channel SNRs are typically comparable, $\mathrm{SNR}_{AE}$ is generally about $\sqrt{2}$ times either one.

\section{Search Configuration}
\label{section:Search Configuration}
\subsection{Data Description}
We simulate one year of TianQin data sampled at $1\,\mathrm{Hz}$. The data contain stationary Gaussian instrumental noise and the TianQin responses to approximately $2.6\times10^{7}$ Galactic DWDs; no other classes of gravitational-wave sources are included. The instrumental noise is generated in the frequency domain from the theoretical TianQin $AE$-channel noise PSD obtained from the link-noise propagation described after Equation~\eqref{eq:tdAET}, and is then transformed to the time domain.

\begin{figure}[htbp]
    \centering
    \includegraphics[width=1\linewidth]{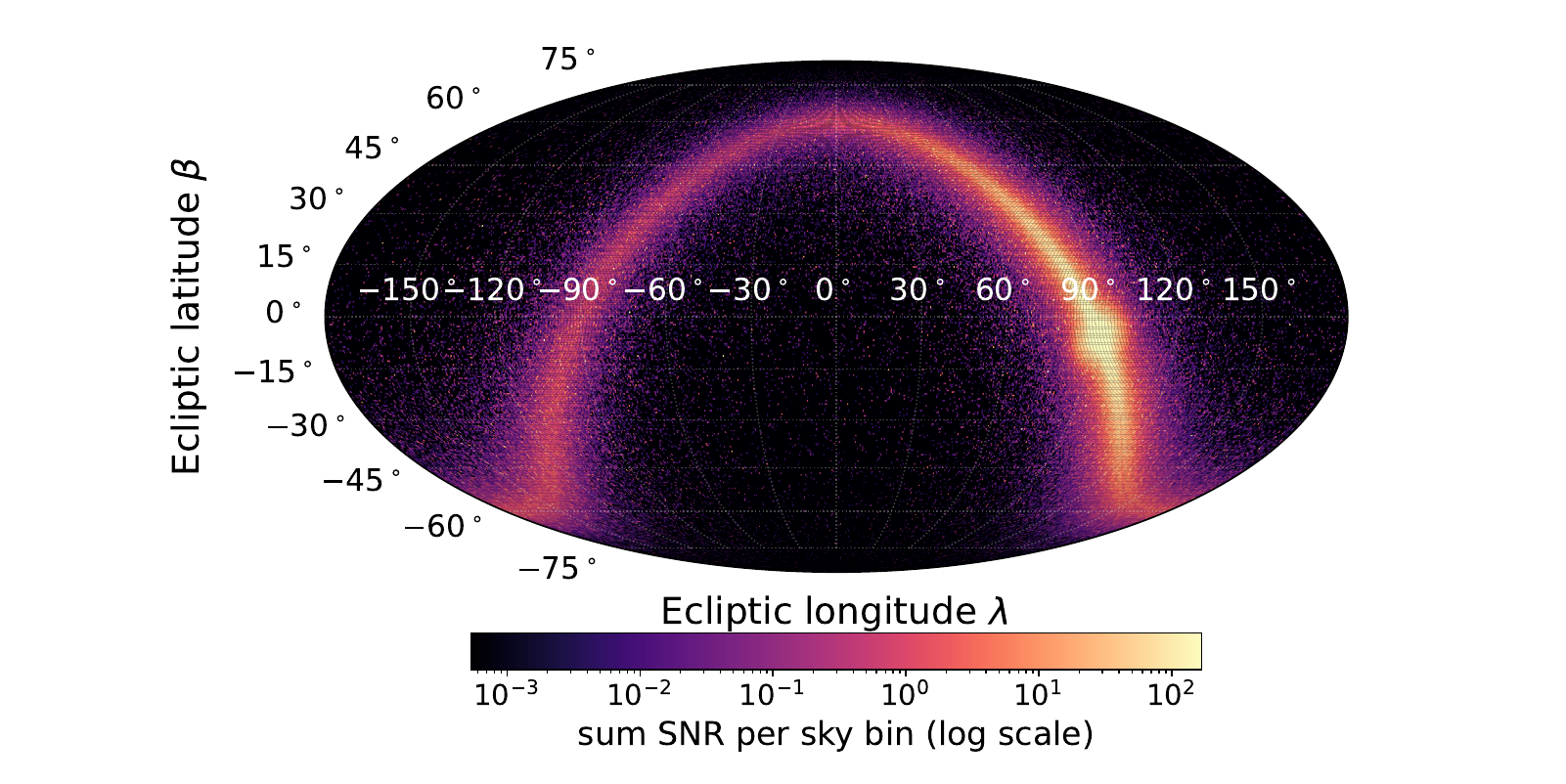}
    \caption{\raggedright Sky map of the source-SNR distribution. Here source SNR denotes the single-channel $\mathrm{SNR}_A$, and the color scale gives the sum of $\mathrm{SNR}_A$ over the sources in each sky bin.}
    \label{fig:Source_SNR_posi}
\end{figure}

We adopt the synthetic Galactic DWD catalog developed by \citet{Korol:2017qcx}, restricted to detached systems with frequencies above $10^{-5}\,\mathrm{Hz}$, and calculate each response with the fast algorithm introduced below. Figure \ref{fig:Source_SNR_posi} shows the source SNR distribution across the sky in the SSB frame.

A useful comparison can be made with the theoretical forecast of \citet{Huang:2020rjf}, which used the same synthetic population and adopted $\mathrm{SNR}>7$ for resolvable Galactic DWDs. Their analysis assumed TianQin's ``3+3'' observing scheme, so the accumulated observing time in their two-year mission case is approximately equal to the one year of continuous data analyzed here. They predicted 5292 resolvable sources for that case. However, after estimating the Galactic foreground, they omitted it from the noise PSD used in the subsequent detectability calculation. By contrast, when we evaluate $\mathrm{SNR}_{AE}$ over the full injected-catalog frequency range above $10^{-5}\,\mathrm{Hz}$ using a total PSD that includes both instrumental noise and the unresolved Galactic foreground, 4219 sources in our one-year data set satisfy $\mathrm{SNR}_{AE}>7$. Including the foreground raises the effective noise level and makes the same nominal SNR threshold more restrictive, so the smaller detectable population obtained here is consistent with the different SNR definitions. This 4219-source forecast-comparison set is not the denominator used for search completeness. As detailed in Section~\ref{section:foreground search psds}, the latter is restricted to the nominal $0$--$10\,\mathrm{mHz}$ search band and is selected with the converged iterative $S_{\rm th}(f)$ prescription, which yields 4150 sources at the nominal $\mathrm{SNR}_{AE}>6.8$ threshold. The different frequency ranges and PSD constructions therefore explain why the lower nominal threshold does not imply a larger quoted population.

\subsection{Fast Generation of DWD Binary Gravitational Waveform Response}
\label{section:fast waveform generation}

Generating direct time-domain responses for the full simulated population would be computationally expensive. Following the slow--fast decomposition introduced by \citet{Cornish:2007if}, we implement a fast method for generating the TianQin response to DWD signals.

According to Equation \ref{eq:SRFDR}, we isolate the rapidly oscillating carrier factor $e^{i\omega t}$ from the remaining response factor:
\begin{eqnarray}
    &&-\frac{i\omega L_l}{2c}e^{-i\omega\frac{k_ar^a_r}{c}+\frac{i\dot\omega}{2}(t-\frac{k_ar^a_r}{c})^2+\frac{i\ddot\omega}{6}(t-\frac{k_ar^a_r}{c})^3 +i\phi_0} \nonumber\\
    &&(A_+F^+_{l}-iA_\times F^\times_{l})\mathcal T_l,
    \label{eq:Slow}
\end{eqnarray}

We call $e^{i\omega t}$ the fast term and Equation~\eqref{eq:Slow} the slow term. The latter carries the detector modulation and intrinsic frequency evolution through $\dot\omega=2\pi\dot f$ and $\ddot\omega=2\pi\ddot f$. Its fastest component is the amplitude modulation due to TianQin's orbital motion, whose characteristic frequency is $3.18\times10^{-6}\,\mathrm{Hz}$, orders of magnitude below a typical DWD carrier frequency. Consequently, the slow term has a narrow bandwidth and can be sampled at a correspondingly lower rate under the Nyquist--Shannon criterion. Convolving the frequency-domain representation of the slow term with that of the fast term reconstructs the full response while greatly reducing the number of required samples.

The fast term $e^{i\omega t}$ is monochromatic, and its frequency-domain representation is a Dirac delta function. Convolution with this delta function therefore reduces to a direct shift of the slow term's frequency-domain waveform to the intrinsic frequency $f_0$. Because $f_0$ is generally not an integer multiple of the frequency resolution $1/T$, where $T$ is the observation duration, a phase correction must account for the fractional-bin offset. Using the standard nearest-integer operation $\operatorname{round}$, the correction is
\begin{eqnarray}
    e^{-2\pi i(\frac{\operatorname{round}(f_0T)}{T}-f_0)t},
    \label{eq:phaseerror}
\end{eqnarray}

\begin{figure}[htbp]
    \centering
    \includegraphics[width=1\linewidth]{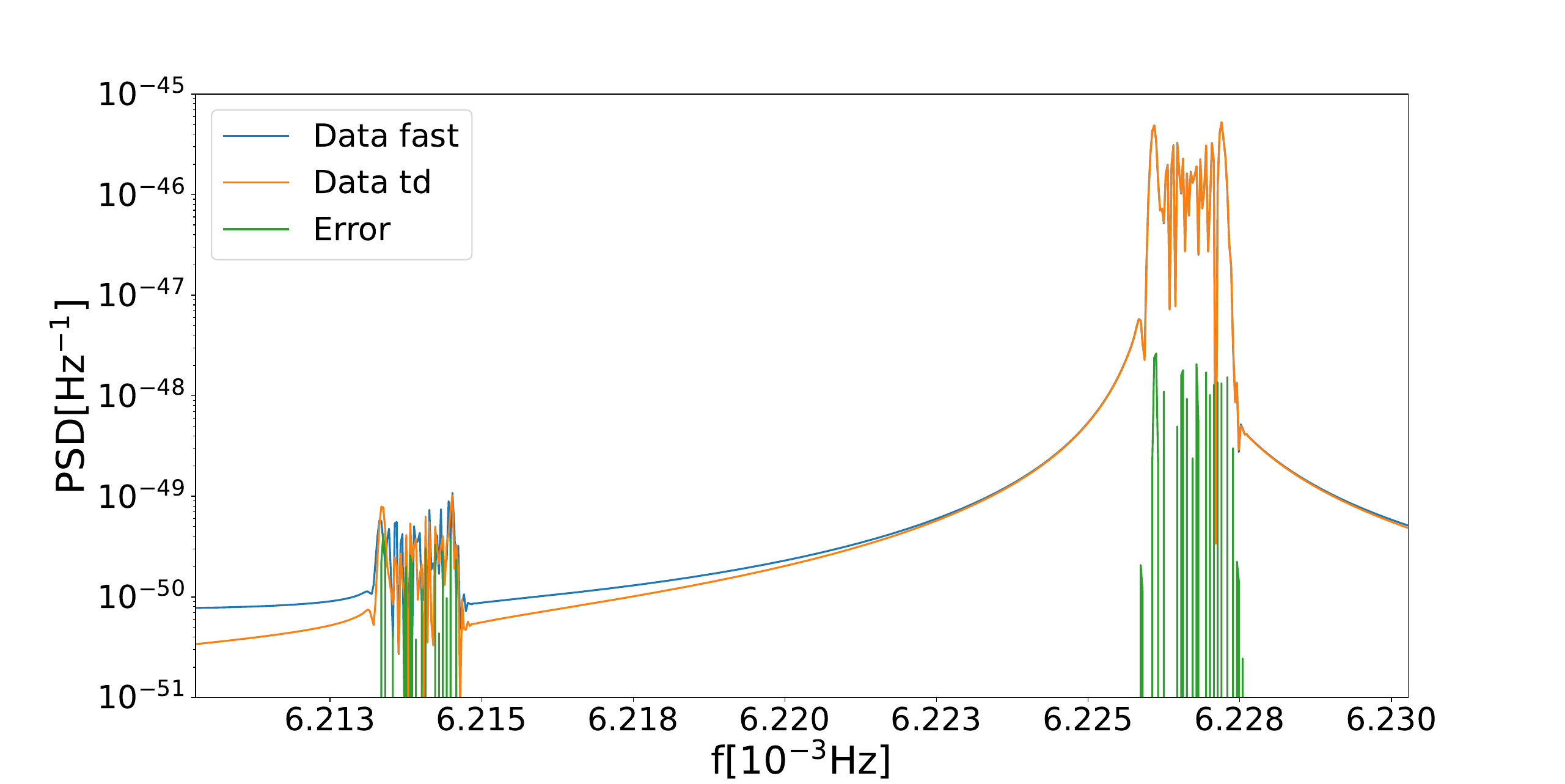}
    \caption{\raggedright Comparison between the response generated directly in the time domain and that produced by the fast waveform-generation algorithm.}
    \label{fig:data compare}
\end{figure}

Here, $\operatorname{round}(f_0T)/T-f_0$ is the offset between the true signal frequency and the discrete frequency to which the waveform is shifted. Figure \ref{fig:data compare} compares a response generated directly in the time domain with one produced by the fast waveform-generation algorithm. Their normalized waveform overlap, hereafter called the fitting factor (FF), is 0.9991, and the accelerated algorithm generates one waveform in approximately $1.5\,\mathrm{ms}$. The high FF verifies that the slow--fast construction provides the required accuracy at substantially lower cost.

\section{SEARCH STRATEGY}
\label{section:SEARCH STRATEGY}

We construct a two-stage search pipeline for first-generation TianQin TDI data, following \citet{Lu:2022ywf}. The coarse search scans the full search space efficiently, but its narrow-band approximation and discrete grid can shift the statistic maximum. The resulting candidates are therefore refined with the Nelder--Mead algorithm in the fine search. This strategy combines a fast global scan with accurate local recovery of the source parameters before waveform synthesis and subtraction.

Figure~\ref{fig:way} summarizes the complete workflow. In each round, the coarse search identifies above-threshold grid points, frequency clustering selects representatives for the fine search, and the optimized waveforms are subtracted. The residual and its PSD then provide the input to the next round. Injection information is kept outside the search loop and is used only to define the detectable population and validate the final catalog.

\begin{widetext}
\noindent\begin{minipage}{\textwidth}
\centering
\includegraphics[width=1\linewidth]{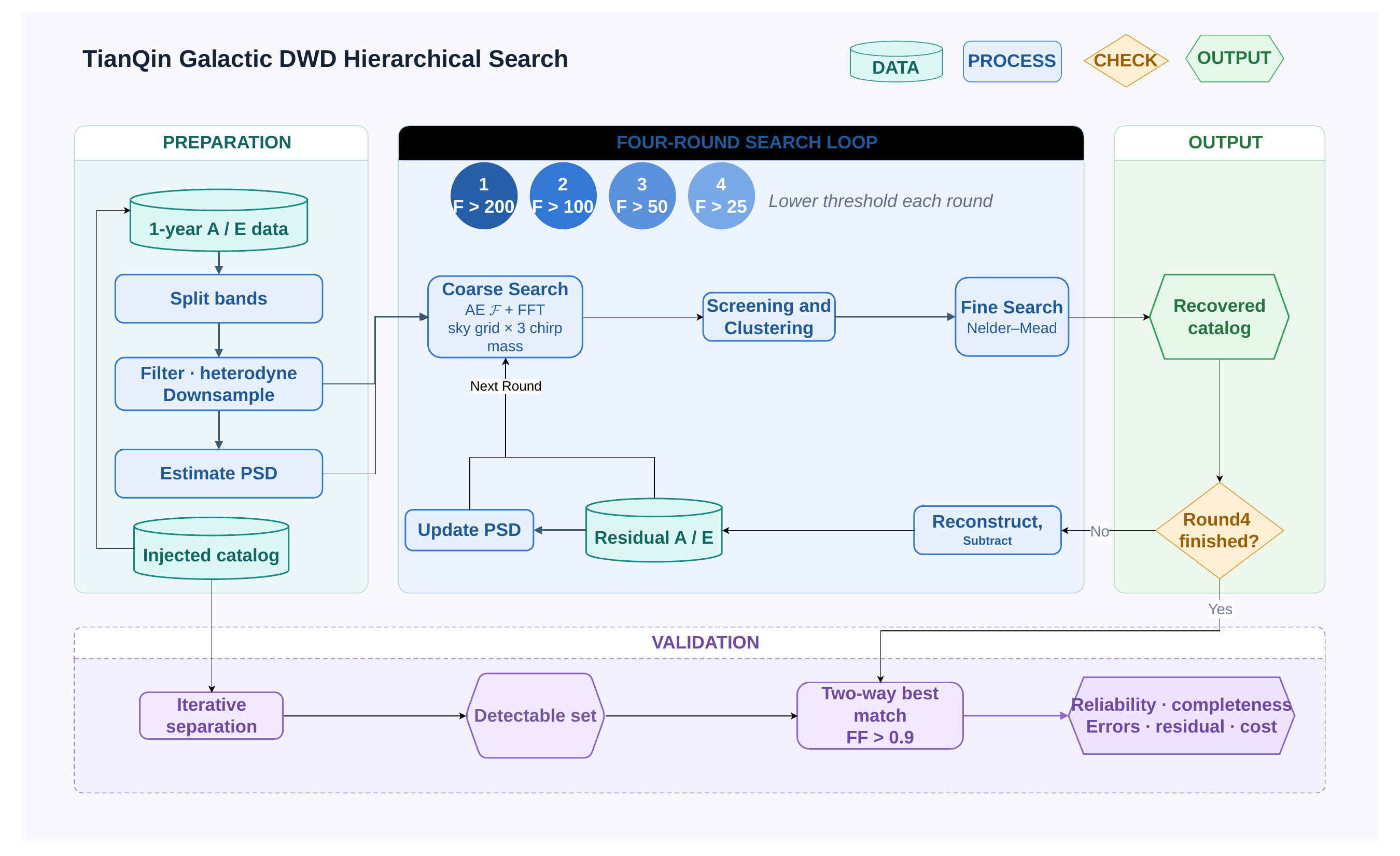}
\captionof{figure}{\label{fig:way}\raggedright Hierarchical-search and catalog-validation workflow. Four search rounds use $\mathcal F$-statistic thresholds of 200, 100, 50, and 25. Injection information is used only to define the detectable population and validate the recovered catalog.}
\end{minipage}\par
\end{widetext}

\subsection{Coarse Search}

The coarse search uses three complementary reductions. A narrow-band approximation casts the frequency scan of the $\mathcal F$-statistic into an approximate Fourier-transform form, enabling FFT acceleration; down-sampled data and under-sampled templates shorten the time series; and a regular lattice efficiently covers the remaining parameter coordinates. The following subsections describe these steps in this order.

\subsubsection{FFT Acceleration}
\label{section:FFT acceleration algorithm}

At every sky-position and frequency-derivative template, the coarse search must evaluate the $\mathcal F$-statistic at all trial carrier frequencies in a narrow band. Recomputing the required data projections independently at each frequency would repeat nearly identical operations. To expose the common structure of these calculations, we first rewrite the joint statistic at a generic trial frequency $f$.

The annual Doppler phase at this frequency is
\begin{eqnarray}
    \Phi_D(t;f)=\frac{2\pi f R}{c}\cos\beta \cos(\Omega t +\eta_0 -\lambda),
    \label{eq:Dopplerphase}
\end{eqnarray}
where $R$ is the mean Earth--Sun distance introduced in Section~\ref{section:Overview of TianQin}, $\Omega=2\pi f_m$ is the Earth's orbital angular frequency, and $\beta$ and $\lambda$ specify the source direction. The phase $\eta_0$ is the initial phase of the Earth's projected heliocentric position; with the orbital convention of Equation~\eqref{eq:earth center}, $\eta_0=\kappa_0-\beta_\oplus$. Following \citet{Krolak:2004xp}, the four real data projections $x_1$--$x_4$ in Equation~\eqref{eq:getF1} can be encoded by two complex projections, $N^u$ and $N^v$. Under the equal-$A/E$-noise approximation $S_A(f)=S_E(f)\equiv S_n(f)$, the joint $AE$-channel $\mathcal F$-statistic takes the form
\begin{eqnarray}
    \mathcal F_{AE}(f)&=&\frac{2T}{S_n(f)\left(UV-|Q+iP|^2\right)}\nonumber\\
    &&\times\left[V|N^u|^2+U|N^v|^2\right.\nonumber\\
    &&\left.-2\,\mathrm{Re}\left[(Q+iP)N^uN^{v*}\right]\right],
    \label{eq:FFTFAE}
\end{eqnarray}

The four scalar normalization coefficients are
\begin{eqnarray}
    U&=&2\langle h_1^Ah_1^A\rangle+2\langle h_1^Eh_1^E\rangle,\nonumber\\
    V&=&2\langle h_2^Ah_2^A\rangle+2\langle h_2^Eh_2^E\rangle,\nonumber\\
    Q&=&2\langle h_1^Ah_2^A\rangle+2\langle h_1^Eh_2^E\rangle,\nonumber\\
    P&=&2\langle h_1^Ah_4^A\rangle+2\langle h_1^Eh_4^E\rangle,
    \label{eq:FFTFAEpara1}
\end{eqnarray}

Here, $\langle q\rangle=T^{-1}\int_0^Tq(t)\,dt$ denotes a time-domain average over the observation. To define the data projections, let $\boldsymbol n_i(t)$, $i=1,2,3$, denote the three arm directions entering the low-frequency TDI response and define
\begin{equation}
 U_i=-\frac{1}{2}\left[(\boldsymbol u\!\cdot\!\boldsymbol n_i)^2-(\boldsymbol v\!\cdot\!\boldsymbol n_i)^2\right],
 \qquad
 V_i=(\boldsymbol u\!\cdot\!\boldsymbol n_i)(\boldsymbol v\!\cdot\!\boldsymbol n_i),
\end{equation}
where $\boldsymbol u$ and $\boldsymbol v$ are the polarization-basis vectors defined in Equation~\eqref{eq:SRFDR}. The coarse-stage phase model neglects the $\ddot f$ term retained in the full waveform model, because its contribution is negligible for coarse candidate acquisition over the searched DWD parameter range. With the shorthand $\phi_t(f)=2\pi ft+\pi\dot f t^2+\Phi_D(t;f)$, the projections are
\begin{eqnarray}
    &N^u=4\sqrt2(\frac{2\pi fL}{c})\sin(\frac{2\pi fL}{c})\langle (d_A ((U_2-U_1)\nonumber\\
    &-(U_3-U_2))+ \sqrt3d_E(U_3-U_1))e^{i\phi_t(f)}\rangle,\nonumber\\
    &N^v=4\sqrt2(\frac{2\pi fL}{c})\sin(\frac{2\pi fL}{c})\langle (d_A ((V_1-V_2)\nonumber\\
    &-(V_2-V_3))+ \sqrt3d_E(V_1-V_3))e^{i\phi_t(f)}\rangle,
    \label{eq:FFTFAEpara2}
\end{eqnarray}

Here, $d_A$ and $d_E$ denote the data in the TDI $A$ and $E$ channels, respectively, and $L$ is the detector arm length. For example, the time average entering $N^u$ can be written as
\begin{eqnarray}
    \mathcal I^u(f)&=&\frac{1}{T}\int_0^T
    \left[d_A((U_2-U_1)-(U_3-U_2))\right.\nonumber\\
    &&\left.+\sqrt3d_E(U_3-U_1)\right]\nonumber\\
    &&\times
    e^{i(\pi\dot f t^2+\Phi_D(t;f))}e^{i2\pi ft}\,dt,
    \label{eq:FFTcore}
\end{eqnarray}
The analogous expression holds for $\mathcal I^v(f)$. For a narrow band $[f_1,f_2]$, the response prefactor in Equation~\eqref{eq:FFTFAEpara2} and the Doppler phase in Equation~\eqref{eq:FFTcore} are evaluated at the band center $f_c=(f_1+f_2)/2$; the geometric factors $U_i,V_i$ and the chirp term are already fixed by the current sky-position and $\dot f$ template. Thus, only the carrier factor $e^{i2\pi ft}$ varies across the frequency bins, and $\mathcal I^u(f)$ and $\mathcal I^v(f)$ take the form of discrete Fourier transforms. An FFT evaluates all $N$ frequency bins in $\mathcal O(N\log N)$ operations, instead of the $\mathcal O(N^2)$ operations required by evaluating them independently \cite{CooleyTukey:1965}. The carrier frequency remains a searched dimension represented by the FFT bins rather than by separate lattice points.

Because the narrow-band approximation does not retain the full frequency dependence of the response and can shift the approximate statistic maximum, this FFT algorithm is used only for candidate acquisition in the coarse search and is not used in the subsequent fine search.

The FFT expressions assume constant, equal arm lengths. For prescribed time-dependent delays, the response remains linear in the four amplitude coefficients, so analytic maximization can be retained with recomputed basis functions and noise weighting \cite{Cutler:2005Fstat}. The FFT approximation and laser-noise cancellation would require reassessment, including second-generation TDI \cite{TDI5,TQ2TDI}; the associated detection loss has not been quantified here.

For a one-year observation, the intrinsic frequency resolution is $1/T\simeq3\times10^{-8}\,\mathrm{Hz}$. A signal frequency generally lies between discrete Fourier frequencies, so evaluating the statistic only on the unpadded DFT grid can underestimate its maximum; this is the picket-fence, or scalloping, effect. We therefore use eightfold zero-padding before applying the FFT, which reduces this peak-sampling loss by evaluating the same finite-record transform on a grid with spacing $1/(8T)$.

\begin{samepage}
Specifically, if $y_n$, $n=0,\ldots,N-1$, denotes an FFT input series with cadence $\Delta t$, padding it to $M$ samples gives
\begin{equation*}
 Y_M(k)=\sum_{n=0}^{N-1}y_n e^{-2\pi i kn/M},
 \qquad f_k=\frac{k}{M\Delta t}.
\end{equation*}
\end{samepage}
The sum still contains only the original $N$ samples; the additional FFT bins sample the same transform at more frequencies and are correlated. The likelihood, time averages, and template normalization retain the original observation duration $T=N\Delta t$. In particular, the appended zeros are not treated as additional observations or as evidence that a binary stops emitting after $T$. Zero-padding neither extends the observation nor adds independent information or improves the intrinsic resolution $1/T$.

\begin{figure}[htbp]
\centering
    \includegraphics[width=1\linewidth]{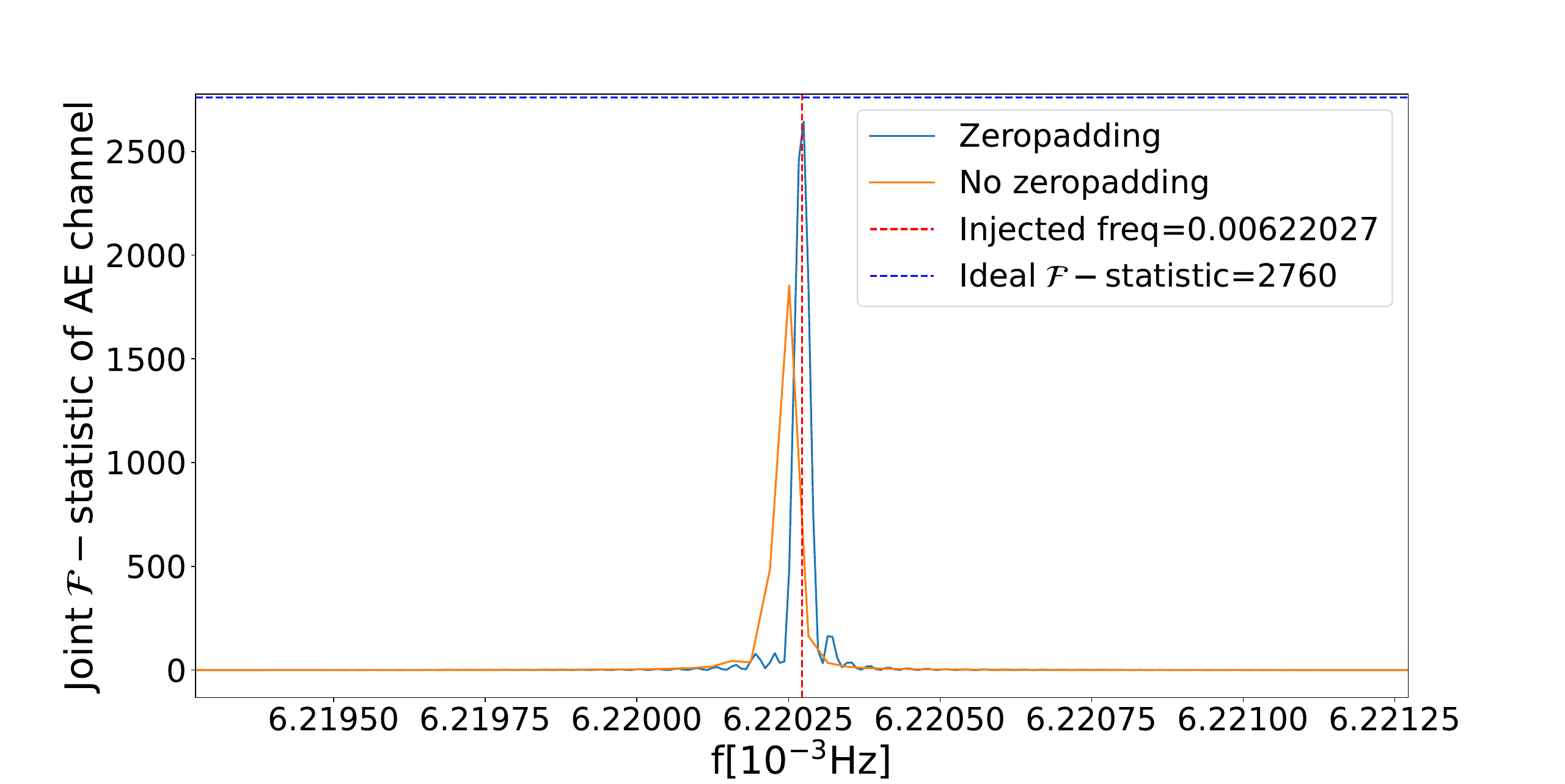}

    \caption{\raggedright $\mathcal F$-statistic near an injected signal with and without zero-padding. Zero-padding reduces the DFT picket-fence loss but does not change the intrinsic resolution $1/T$.}
    \label{fig:zero-paddingfft}
\end{figure}

Figure \ref{fig:zero-paddingfft} compares the $\mathcal F$-statistic near the same injected signal with and without zero-padding. The relevant improvement is the recovered maximum: after zero-padding, the sampled peak height is closer to the reference value indicated by the dashed line. The comparison does not imply an improvement in the intrinsic frequency resolution.

\subsubsection{Data Down-Sampling and Under-Sampled Templates}

The simulated data span one year and are sampled at $1\,\mathrm{Hz}$, giving 31,536,000 samples per channel. Repeatedly evaluating the $\mathcal F$-statistic on series of this length would remain expensive even after the FFT reformulation. Because a DWD response is quasi-monochromatic, however, only a narrow frequency interval is needed in each search band. We can therefore isolate that interval, heterodyne it to near zero frequency, and resample it at a much lower rate while preserving the relevant waveform content with a small, controlled mismatch. In practice, we down-sample by a factor of 3375; this factor divides the full data length exactly and leaves $9344=2^7\times73$ samples per channel, substantially reducing the cost of each statistic evaluation. This length supports substantial FFT acceleration, although it is not a pure power of two and therefore leaves room for further speedup through a more FFT-favorable reduced-series length.

We divide the data into frequency bands and apply a band-pass filter to isolate each band of interest. The nominal band width must exceed the total spectral extent produced by Doppler broadening, intrinsic frequency evolution, and TianQin's rotational modulation; the expected extent is approximately $2\times10^{-5}\,\mathrm{Hz}$. We adopt nominal bands of width $f_2-f_1=10^{-4}\,\mathrm{Hz}$. To retain signals near a shared band boundary, the filtering intervals of adjacent analysis bands overlap. For each nominal interval $[f_1,f_2]$, we extend the nonzero support to $[f_1-\epsilon,f_2+\epsilon]$, with $\epsilon=2\times10^{-5}\,\mathrm{Hz}$, and use the following Tukey-type frequency-domain mask:
\begin{equation}
W_{\rm BP}(f)=
\begin{cases}
0, & f<f_1-\epsilon,\\
\frac{1}{2}\!\left[1-\cos\!\left(\pi\frac{f-f_1+\epsilon}{\epsilon}\right)\right],
& f_1-\epsilon\leq f<f_1,\\
1, & f_1\leq f\leq f_2,\\
\frac{1}{2}\!\left[1+\cos\!\left(\pi\frac{f-f_2}{\epsilon}\right)\right],
& f_2<f\leq f_2+\epsilon,\\
0, & f>f_2+\epsilon.
\end{cases}
\label{eq:downsample-bandpass}
\end{equation}
Thus, the unit-gain passband has a width of $10^{-4}\,\mathrm{Hz}$, each raised-cosine transition has a width of $2\times10^{-5}\,\mathrm{Hz}$, and the total nonzero support is $1.4\times10^{-4}\,\mathrm{Hz}$. In the conventional Tukey-window parametrization this corresponds to $\alpha=2\epsilon/(f_2-f_1+2\epsilon)\simeq0.286$.

The mask is evaluated directly on the native real-FFT frequency grid of the complete time series. For $N=31{,}536{,}000$ samples and a sampling interval $\Delta t=1\,\mathrm{s}$, the frequency spacing is $1/(N\Delta t)=3.17\times10^{-8}\,\mathrm{Hz}$, so each transition contains approximately 631 Fourier bins. Fourier coefficients outside the support of Equation~\eqref{eq:downsample-bandpass} are set to zero.

After band-pass filtering, we heterodyne the data to move the band of interest to low frequency. For example, write the signal as $s(t)=a_0\sin(2\pi f_0 t+\phi_0)$, where $a_0$ is its amplitude, $f_1<f_0<f_2$, and $f_1$ and $f_2$ are the edges of the nominal frequency band. In accordance with the numerical implementation, the heterodyned signal is
\begin{eqnarray}
    s_{\rm het}(t)=2a_0\sin(2\pi f_0 t+\phi_0)\cos(2\pi (f_1-\epsilon)t),
    \label{eq:downsample}
\end{eqnarray}

\begin{figure}[htbp]
    \centering
    \includegraphics[width=1.0\linewidth]{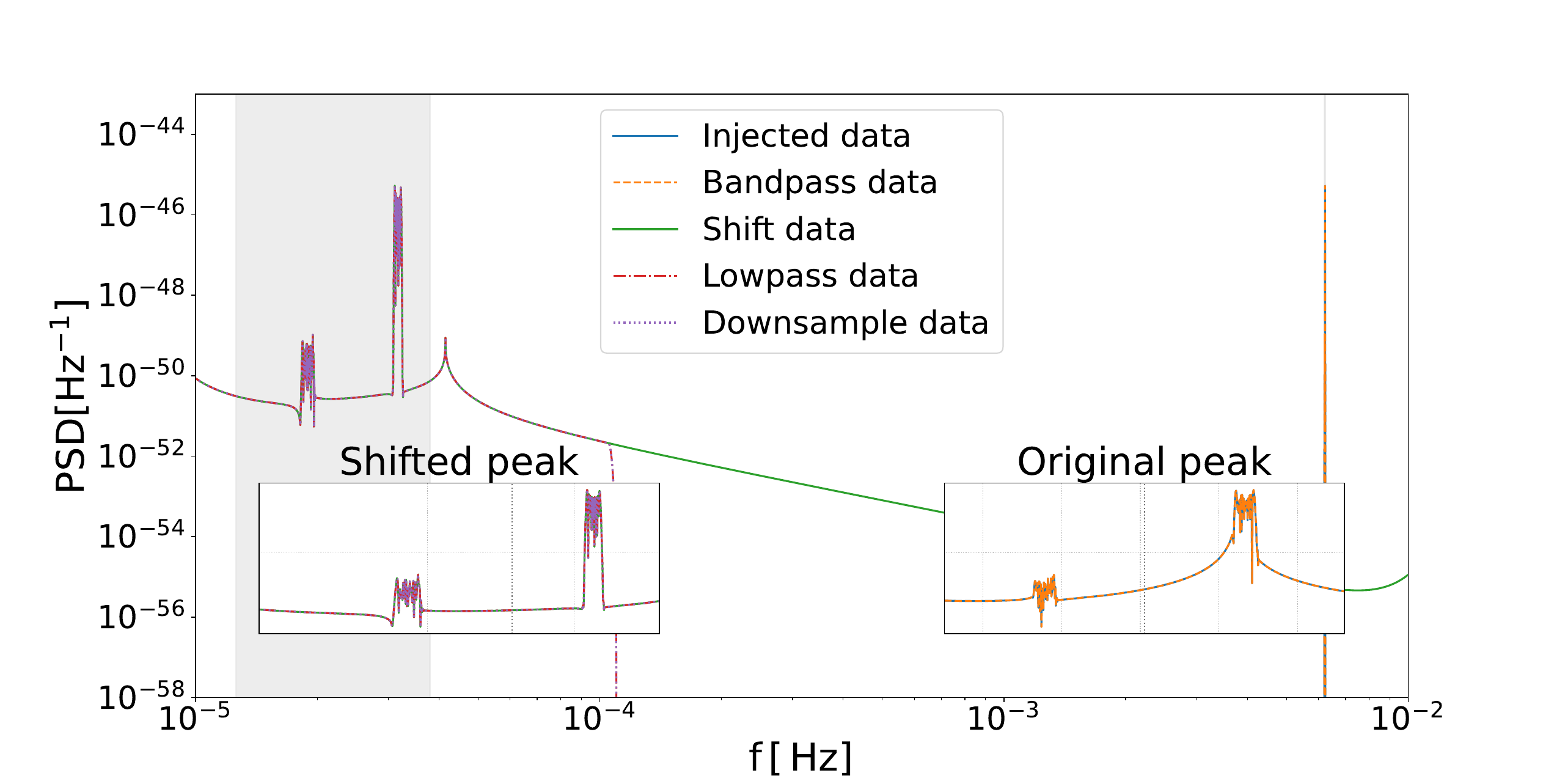}
    \caption{\raggedright Down-sampling procedure for a single signal. After band-pass filtering, the data are heterodyned, low-pass filtered to remove the sum-frequency component, and resampled at a lower rate.}
    \label{fig:DownSampling}
\end{figure}

$s_{\rm het}(t)$ contains components at the sum and difference frequencies, $f_0+f_1-\epsilon$ and $f_0-f_1+\epsilon$. A second frequency-domain mask removes the sum-frequency component. Under the frequency shift by $f_1-\epsilon$, the upper edge $f_2$ of the nominal band maps to $f_2-f_1+\epsilon$, whereas the upper edge $f_2+\epsilon$ of the extended filter support maps to $f_2-f_1+2\epsilon$. We therefore define
\begin{equation}
\begin{aligned}
f_{\rm pass}&=f_2-f_1+\epsilon=1.2\times10^{-4}\,\mathrm{Hz},\\
f_{\rm stop}&=f_2-f_1+2\epsilon=1.4\times10^{-4}\,\mathrm{Hz}.
\end{aligned}
\end{equation}
Here, $f_{\rm pass}$ is the upper edge of the unit-gain low-pass region and the start of its transition, while $f_{\rm stop}$ is the frequency at which that transition reaches zero and the stopband begins. The low-pass response used in the calculation is
\begin{equation}
W_{\rm LP}(f)=
\begin{cases}
1, & 0\leq f\leq f_{\rm pass},\\
\frac{1}{2}\!\left[1+\cos\!\left(\pi\frac{f-f_{\rm pass}}{\epsilon}\right)\right],
& f_{\rm pass}<f\leq f_{\rm stop},\\
0, & f>f_{\rm stop}.
\end{cases}
\label{eq:downsample-lowpass}
\end{equation}
Because both masks are applied in sequence, the response of the complete filtering chain is their product. The filtered series is then decimated by retaining every 3375th time-domain sample. The output sampling frequency is $f_{\rm s,out}=1/3375=2.96296\times10^{-4}\,\mathrm{Hz}$, corresponding to a Nyquist frequency of $f_{\rm Ny,out}=1.48148\times10^{-4}\,\mathrm{Hz}$. The low-pass mask has reached zero at $f_{\rm stop}=1.4\times10^{-4}\,\mathrm{Hz}$, leaving a guard interval of $8.15\times10^{-6}\,\mathrm{Hz}$ below the output Nyquist frequency. Figure \ref{fig:DownSampling} illustrates this procedure for a single signal.

To evaluate the $\mathcal F$-statistic, the templates must be represented at the same sampling rate as the down-sampled data. Generating full-rate templates and subsequently down-sampling each one would be expensive, so we combine the heterodyne described above with the slow--fast construction of Section~\ref{section:fast waveform generation}. For each of the four intrinsic basis functions $h_l^\mu$ in Equation~\eqref{eq:SingleI}, we generate the slowly varying component directly at the reduced sampling rate, shift it to the heterodyned template frequency $f_0-f_1+\epsilon$, and form the TDI combinations in the frequency domain. The templates thus match the reduced-rate data without requiring an intermediate full-rate waveform.

\begin{figure}[htbp]
    \centering
    \includegraphics[width=1.0\linewidth]{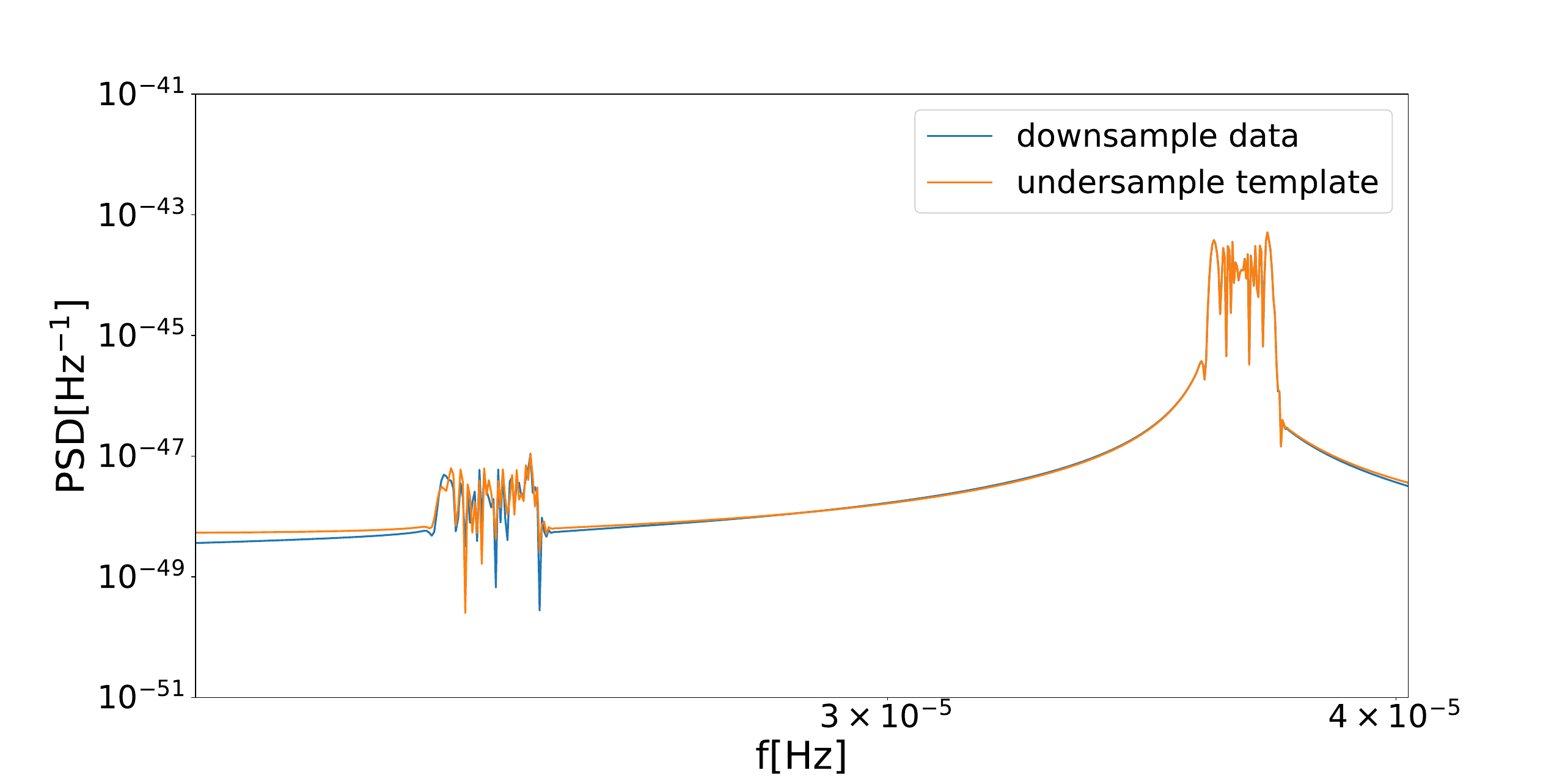}
    \caption{\raggedright Comparison of the down-sampled data and an under-sampled template for the same signal.}
    \label{fig:UnderSampling}
\end{figure}

Figure \ref{fig:UnderSampling} compares the down-sampled data with an under-sampled template for the same signal in the frequency domain. The two waveforms have a fitting factor of 0.998, and generating one under-sampled template takes approximately $2\,\mathrm{ms}$.

\subsubsection{Regular Lattice}
In the coarse search process, we use a lattice-based template bank. The search speed depends directly on the number of templates, so we seek to minimize this number while limiting the fractional statistic loss $m\simeq1-\mathcal F(\theta+\Delta\theta)/\mathcal F(\theta)$ for small parameter offsets $\Delta\theta$. Following \citet{Blaut:2009si}, we use the approximately quadratic metric in the intrinsic parameter space to construct an efficient regular lattice.

With the frequency in the Doppler phase fixed at the band center by the narrow-band approximation, Equation~\eqref{eq:Dopplerphase} can be written as
\begin{eqnarray}
    &\Phi_D(t;f_c)=A\cos(\Omega t)+B\sin(\Omega t),\nonumber\\
    &A=\frac{2\pi f_c R}{c}\cos\beta\cos(\lambda-\eta_0),\nonumber\\
    &B=\frac{2\pi f_c R}{c}\cos\beta\sin(\lambda-\eta_0).
    \label{eq:LINE phase}
\end{eqnarray}
Using the Doppler coordinates $A$ and $B$, the intrinsic parameter space changes from $\{\omega, \dot\omega,\beta, \lambda\}$ to $\{\omega, \dot\omega,A, B\}$. In the transformed coordinates introduced by \citet{Blaut:2009si}, the reduced Fisher matrix that describes changes in the $\mathcal F$-statistic is approximately constant and can be written as
\begin{eqnarray}
    \Gamma_4=\left[
\begin{matrix}
    \frac{T^2}{12}&\frac{T^3}{24}&0&-\frac{1}{\Omega}\\
    \frac{T^3}{24}&\frac{T^4}{45}&\frac{1}{\Omega^2}&-\frac{T}{2\Omega}\\
    0&\frac{1}{\Omega^2}&\frac{1}{2}&0\\
    -\frac{1}{\Omega}&-\frac{T}{2\Omega}&0&\frac{1}{2}\\
\end{matrix}
\right],
\label{eq:matric}
\end{eqnarray}

Here, $\Omega$ is the Earth's orbital angular frequency around the Sun, and $T$ is the observation time.

We use this metric to construct an efficient grid in a parameter space of the required dimensionality, such as a hexagonal lattice in two dimensions or a body-centered-cubic (BCC) lattice in three dimensions. As an example, consider a BCC lattice in the three-dimensional space $\{\dot\omega,A,B\}$. The corresponding metric is
\begin{eqnarray}
    \Gamma_3=\left[
\begin{matrix}
    \frac{T^4}{45}&\frac{1}{\Omega^2}&-\frac{T}{2\Omega}\\
    \frac{1}{\Omega^2}&\frac{1}{2}&0\\
    -\frac{T}{2\Omega}&0&\frac{1}{2}\\
\end{matrix}
\right],
\label{eq:matric2}
\end{eqnarray}

Because the metric tensor is symmetric and positive definite, it admits the Cholesky decomposition $\Gamma_3=LL^{\mathsf T}$. The lower-triangular factor is
\begin{eqnarray}
    L=\left[
\begin{matrix}
    \frac{\sqrt{5}T^2}{15}&0&0\\
    \frac{3\sqrt{5}}{\Omega^2T^2}&\frac{\sqrt{2\Omega^4T^4-180}}{2\Omega^2T^2}&0\\
    -\frac{3\sqrt 5}{2\Omega T}&\frac{45\sqrt 2}{2\Omega T\sqrt{\Omega^4T^4-90}}&\frac{1}{2}\sqrt{\frac{2\Omega^4T^4-45\Omega^2T^2-180}{\Omega^4T^4-90}}
\end{matrix}
\right],
\label{eq:down matric}
\end{eqnarray}

Let $r$ be the covering radius in Euclidean metric coordinates, so the maximum fractional statistic loss is $m_{\max}=r^2$. An offset vector $\boldsymbol v$ must then satisfy
\begin{eqnarray}
    m(\boldsymbol v)\simeq \boldsymbol v^{\mathsf T}\Gamma_3\boldsymbol v
    =\lVert L^{\mathsf T}\boldsymbol v\rVert^2<r^2,
\label{eq:du1}
\end{eqnarray}

Here, $\boldsymbol v$ is a displacement in the original parameter coordinates, while $L^{\mathsf T}\boldsymbol v$ is the corresponding displacement in Euclidean metric coordinates. We map the parameter-space boundaries into these coordinates, construct a BCC lattice there, and transform the lattice points back with $L^{-\mathsf T}$. This construction enforces the chosen statistic-loss bound with fewer templates than a rectangular grid.

For a two-dimensional bank, we instead construct a hexagonal lattice in the $\{A,B\}$ plane. Apart from using the corresponding two-dimensional metric and hexagonal covering, the boundary mapping and inverse transformation follow the same procedure as in the three-dimensional construction above. In the calculations presented here, we set the design maximum fractional statistic loss to $m_{\max}=0.03$.

The frequency dimension remains part of the full template bank, but it is evaluated simultaneously over each narrow frequency band using the FFT. Consequently, a separate waveform template does not need to be constructed for every frequency point, and the explicitly constructed lattice contains only the remaining intrinsic parameters. In the coarse search adopted below $10\,\mathrm{mHz}$, we choose a small number of fiducial chirp masses; each chirp-mass layer fixes the corresponding $\dot f$ within a band and contains a two-dimensional hexagonal lattice in $\{A,B\}$. If $\dot f$ is instead explicitly gridded over a finite range, the template bank becomes a three-dimensional lattice in $\{\dot f,A,B\}$.

In the production search below $10\,\mathrm{mHz}$, DWD signals evolve slowly enough that we use three fiducial-chirp-mass layers, each carrying a two-dimensional hexagonal lattice in $(A,B)$, rather than a fully three-dimensional lattice that explicitly samples $\dot f$. Within chirp-mass layer $k$, the frequency derivative is fixed by $\mathcal M_k$ at the band-center frequency $f_c$:
\begin{eqnarray}
    \dot f_k=\frac{96\pi^{8/3}}{5}\left(\frac{G\mathcal M_k}{c^3}\right)^{5/3}f_c^{11/3},
\label{eq:fdot}
\end{eqnarray}
where $\mathcal M_k\in\{0.30,0.52,0.87\}\,M_{\odot}$ for $k=1,2,3$ and $M_\odot$ is the solar mass. These values are approximately evenly spaced on a logarithmic grid and span the plausible DWD chirp-mass range. For an equal-mass binary, $\mathcal M=2^{-1/5}m$, so they correspond to component masses of approximately $0.34$, $0.60$, and $1.00\,M_{\odot}$. Every sky-lattice point is therefore evaluated in three chirp-mass layers, with the corresponding representative frequency derivative determined by Equation~\eqref{eq:fdot}. This broadens the chirp coverage without explicitly constructing a densely sampled third lattice dimension.

\begin{figure}[htbp]
    \centering
    \includegraphics[width=1.0\linewidth]{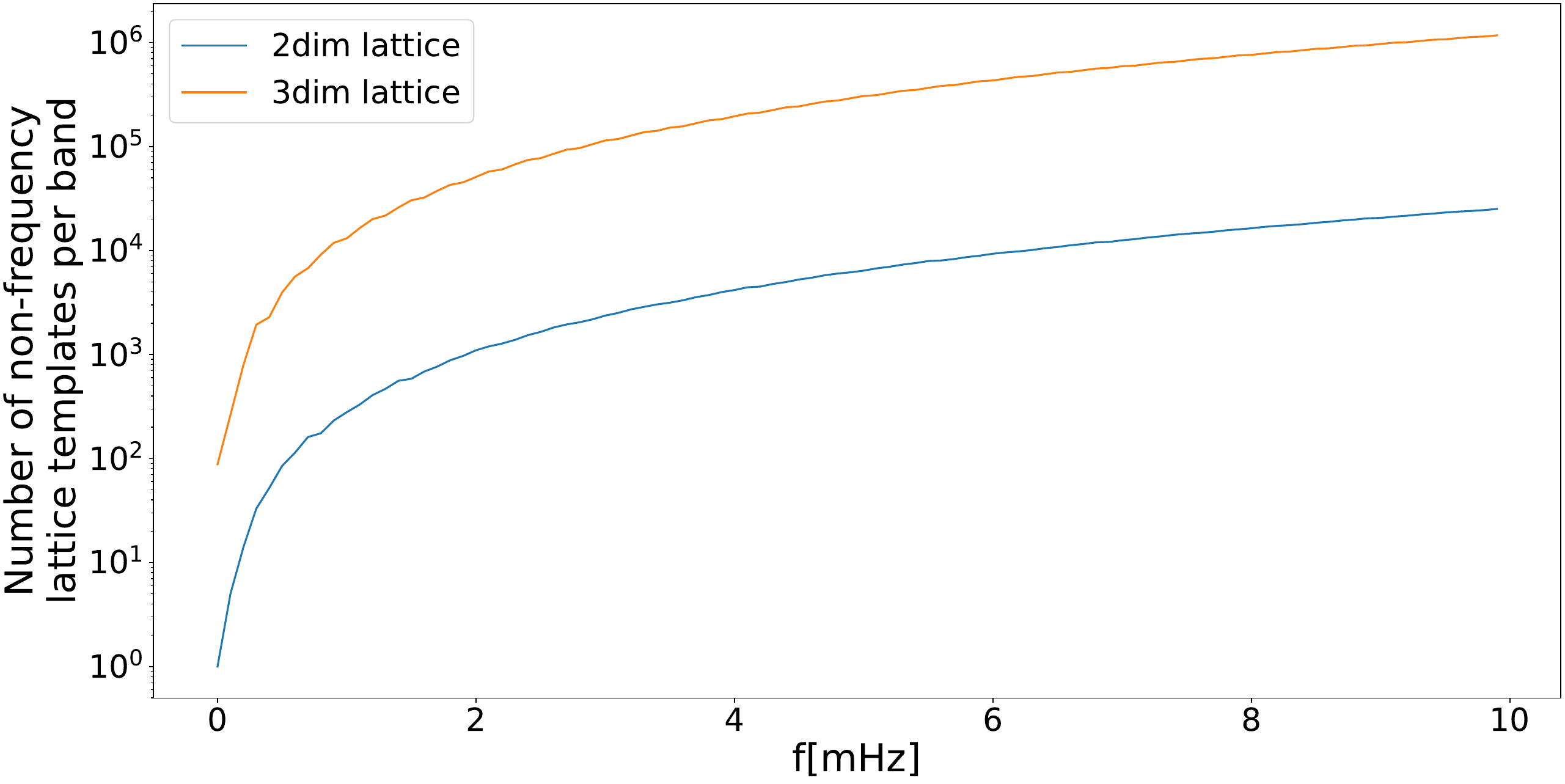}
    \caption{\raggedright Lattice-point counts in each band for the two-dimensional $\{A,B\}$ and three-dimensional $\{\dot f,A,B\}$ banks. The carrier-frequency bins evaluated by the FFT are excluded. The three-dimensional bank uses $\dot f\in[0,4\times10^{-14}]\,\mathrm{Hz\,s^{-1}}$.}
    \label{fig:tem num}
\end{figure}

Figure \ref{fig:tem num} quantifies this saving. The frequency points evaluated by the FFT are not included in the plotted counts. For the fully three-dimensional lattice comparison, we sample $\dot f$ over $[0,4\times10^{-14}]\,\mathrm{Hz\,s^{-1}}$. Summed over all frequency bands, a single two-dimensional chirp-mass layer in $\{A,B\}$ contains approximately $8\times10^5$ lattice points, whereas the three-dimensional $\{\dot f,A,B\}$ bank contains approximately $4\times10^7$. The production search uses three chirp-mass layers, or approximately $2.4\times10^6$ lattice points in total, still far fewer than the fully three-dimensional bank. Thus, the three-layer construction retains broad chirp coverage while controlling the dominant lattice-size cost.

The increase in lattice-point count with frequency follows directly from Equation~\eqref{eq:LINE phase}. At band-center frequency $f_c$, the sky maps to an $(A,B)$ disk of radius $2\pi f_cR/c$. For fixed observation time and maximum mismatch, the cell area of the approximately constant two-dimensional metric is fixed, whereas the disk area grows as $f_c^2$. The number of sky-lattice points per chirp-mass layer therefore grows approximately quadratically with frequency, apart from boundary effects. Physically, the Doppler phase becomes more sensitive to sky-position offsets at higher frequency, requiring a finer angular covering.

\subsection{Fine Search}
The coarse search locates candidates using the FFT approximation, a discrete lattice, and three fiducial-chirp-mass layers, whose corresponding $\dot f$ values are fixed within each band. We then refine all intrinsic parameters with an off-grid local optimization of the $\mathcal F$-statistic, using down-sampled data and parameter-dependent under-sampled templates. In this stage, $\dot f$ is no longer restricted to the three coarse-search values: it is optimized over $[0,4\times10^{-14}]\,\mathrm{Hz\,s^{-1}}$, although the optimizer still evaluates the statistic at a finite sequence of trial points. This step reduces the parameter offsets introduced by the coarse search before waveform reconstruction and subtraction.

In the screening step, every parameter-space point whose $\mathcal F$-statistic exceeds a prescribed threshold $\mathcal F_{\mathrm{th}}$ is retained as a candidate. The retained candidates are then clustered according to frequency. The clustering algorithm proceeds as follows:
1. The candidate with the highest $\mathcal F$-statistic value is selected as the first cluster seed.
2. Any other candidate whose frequency lies within a range of $2\frac{\omega R}{c}\frac{\Omega}{2\pi}$ relative to the seed frequency is assigned to the same cluster. Here, $R$ is the mean Earth--Sun distance, and $\frac{\omega R}{c}\frac{\Omega}{2\pi}$ estimates the Doppler broadening of a signal with angular frequency $\omega$.
3. Steps 1 and 2 are repeated for the remaining unclustered candidates until all candidates are assigned to a cluster.

A single signal can produce several elevated $\mathcal F$-statistic values over a frequency interval of about twice its Doppler width. The clustering step groups these peaks and reduces duplicate follow-up. Several physical sources can also occupy the same cluster, with a strong source masking weaker ones. The highest-statistic representative initializes a fit to one source, whose reconstructed waveform is then subtracted. Searching the residual in the next round can reveal the previously masked sources. Thus, one representative avoids repeated follow-up of the same signal, while successive rounds address overlapping sources.

For each cluster, we proceed as follows:

1. We select the candidate with the highest $\mathcal F$-statistic in the cluster and use its parameters to initialize the Nelder--Mead optimization. The calculation uses the down-sampled data and under-sampled templates described above.

2. At the optimized $\mathcal F$-statistic maximum, we infer the extrinsic parameters, reconstruct the full waveform, and subtract it from the data.

3. We then proceed to the next cluster.

A single source can generate many candidate starting points within the same cluster, and tests show that optimizations initialized from these points usually converge to nearly the same maximum. We therefore refine only the highest-ranked candidate in each cluster, avoiding duplicate solutions.

Across the four rounds, we perform 4489 Nelder--Mead optimizations, one for each cluster representative. Together, they require 2,871,243 direct evaluations of the joint-$AE$ $\mathcal F$-statistic, or about 640 evaluations per optimization. Each evaluation uses one off-grid intrinsic-parameter vector proposed by the optimizer and constructs the corresponding under-sampled template basis.

\subsection{Complete Search Process}

The coarse and fine searches above define the individual components of the pipeline. This subsection explains how they are assembled into the complete four-round search and specifies the two choices that govern the iteration: the staged $\mathcal F$-statistic thresholds and the PSD used in each round. We first motivate the threshold hierarchy and quantify its nominal Gaussian-noise significance, and then describe how the detectable-population, search, and final-residual PSDs are constructed.

\subsubsection{Threshold hierarchy and statistical significance}
\label{section:threshold hierarchy}

The dense foreground makes a single fixed threshold insufficient. If the lowest threshold were applied to the original data, secondary peaks around strong sources, source-confusion features, and noise fluctuations would all enter the candidate set, substantially increasing the number of clusters and costly fine-search follow-ups. Conversely, retaining a high threshold throughout the search would preserve a clean candidate set but miss weaker sources masked by the foreground. We therefore use four rounds with $\mathcal F$-statistic thresholds of 200, 100, 50, and 25. Each round first removes the sources selected at its current threshold; the next round then uses a lower threshold and a PSD re-estimated from the residual. Because at most one representative is removed from each cluster per round, this four-round design assumes that no more than four individually resolvable sources overlap in the same narrow frequency neighborhood. A larger number of overlapping sources would lead to stronger confusion and make their individual resolution difficult.

For a matching signal in Gaussian noise, let $\rho_{AE,\mathrm{search}}$ be the SNR calculated with the PSD of the corresponding search round. The joint statistic $2\mathcal F$ has a non-central $\chi^2$ distribution with four degrees of freedom and non-centrality parameter $\rho_{AE,\mathrm{search}}^2$ \cite{Jaranowski:1998qm,Cutler:2005Fstat,Prix:2006wm}. The mean of a non-central $\chi^2_k$ variable with non-centrality $\rho^2$ is $k+\rho^2$, giving
\begin{equation}
    \mathbb{E}[2\mathcal F]=4+\rho_{AE,\mathrm{search}}^{2}.
    \label{eq:Fexpectation}
\end{equation}
The four thresholds therefore correspond nominally to $\rho_{AE,\mathrm{search}}\simeq19.9$, $14.0$, $9.8$, and $6.8$, respectively. Thus, reducing $\mathcal F_{\mathrm{th}}$ by about a factor of two produces a controlled progression from high-SNR sources to successively weaker populations.

We use a Gaussian-noise model to quantify the nominal significance of the four thresholds. The model has the same PSD as that used in the search, including the unresolved foreground as part of the effective noise. For a fixed template in noise alone, $2\mathcal F\sim\chi^2_4$, so the probability density of $\mathcal F$ is $p(\mathcal F)=\mathcal F e^{-\mathcal F}$ for $\mathcal F\geq0$ \cite{Cutler:2005Fstat}. Integrating this density from $\mathcal F_{\mathrm{th}}$ to infinity gives the single-template tail probability
\begin{equation}
 p_0(\mathcal F_{\mathrm{th}})
 =P(\mathcal F\geq\mathcal F_{\mathrm{th}}\mid\text{noise})
 =(1+\mathcal F_{\mathrm{th}})e^{-\mathcal F_{\mathrm{th}}}.
 \label{eq:FnoiseTail}
\end{equation}
The three fiducial-chirp-mass layers contain approximately $2.4\times10^6$ lattice points, as quantified in Figure~\ref{fig:tem num}. For $T=1\,\mathrm{yr}$, a $10^{-4}\,\mathrm{Hz}$ band contains about 3154 independent Fourier frequencies. This gives $N_{\mathrm{grid}}\simeq7.57\times10^9$ combinations of a lattice point and a Fourier-frequency bin in each round. Zero padding does not add independent cells. We estimate the expected number of noise cells above threshold as $N_{\mathrm{grid}}p_0$.

\begin{table}[htbp]
\caption{Analytical Gaussian-noise estimates for the four coarse-search thresholds. Here $p_0$ is the single-cell tail probability and $N_{\mathrm{grid}}p_0$ is the expected number of above-threshold cells in one search round, with $N_{\mathrm{grid}}=7.57\times10^9$.}
\label{tab:Fthreshold}
\begin{ruledtabular}
\begin{tabular}{ccc}
$\mathcal F_{\mathrm{th}}$ & $p_0$ & Nominal expected cells \\
\hline
200 & $2.78\times10^{-85}$ & $2.11\times10^{-75}$ \\
100 & $3.76\times10^{-42}$ & $2.84\times10^{-32}$ \\
50  & $9.84\times10^{-21}$ & $7.45\times10^{-11}$ \\
25  & $3.61\times10^{-10}$ & $2.73$ \\
\end{tabular}
\end{ruledtabular}
\end{table}

Table~\ref{tab:Fthreshold} shows that the expected number of Gaussian-noise cells is negligible in the first three rounds and becomes of order unity only in the final round. The hierarchy therefore keeps the early candidate sets clean and limits unnecessary follow-up while strong sources are being removed. It then spends the larger candidate budget only after subtraction has reduced masking and the residual PSD has been updated. The result is a staged tradeoff: early rounds prioritize reliability and computational control, whereas the final round prioritizes sensitivity to weak sources and accepts a modest increase in false candidates. These analytical values are a Gaussian-noise reference, not an empirical false-alarm calibration of the full foreground-confused search.

\begin{samepage}
\subsubsection{Foreground and search PSDs}
\label{section:foreground search psds}
The detectable population, the search statistic, and the final diagnostic require PSDs constructed from different information and at different stages of the pipeline. Detectability needs a stable foreground-inclusive reference derived with injection information; the search must instead use a data-driven estimate that evolves with the residual without accessing injections; and the quality of the final subtraction is assessed from the terminal residual. We therefore distinguish three PSDs:
\begin{enumerate}
\item $S_{\rm th}(f)$, the injection-assisted theoretical total PSD used to define the detectable injected population;
\item $S_{\rm search}^{(r,b)}(f)$, the data-driven PSD used to weight search round $r$ in frequency band $b$; and
\item $S_{\rm res}(f)$, the PSD of the final residual after the fourth search round, used only as a diagnostic.
\end{enumerate}
\end{samepage}
Separating these roles prevents injection information from entering the search statistic while retaining a controlled definition of detectability.

\noindent\textit{1. Theoretical PSD $S_{\rm th}(f)$.} We construct $S_{\rm th}(f)$ from the injected parameters with the iterative Littenberg--Cornish procedure \cite{Littenberg:2023xpl}. The initial Welch estimate uses the complete one-year $E$-channel data, sampled at $1\,\mathrm{Hz}$ and containing instrumental noise and all injected DWDs. In Welch's method \cite{Welch:1967}, the time series is divided into finite-length segments and a windowed periodogram is calculated for each; the segment duration sets the frequency spacing of each estimate, while combining multiple segments reduces statistical fluctuations. The overlap advances adjacent segments by less than one full segment length, reusing part of the data to provide more estimates. The Tukey window tapers the ends of each segment while preserving a flat central portion, thereby reducing spectral leakage caused by boundary discontinuities. We use 60000-sample segments, a 40000-sample overlap, a Tukey window with $\alpha=0.2$, one-sided density normalization, and the median across segments. The positive finite PSD samples are interpolated linearly in logarithmic amplitude on the one-year Fourier grid.

The final search threshold $\mathcal F_{\mathrm{th}}=25$ corresponds nominally to $\mathrm{SNR}_{AE}>6.8$ and supplies the catalog detectability threshold. Let $\rho_E$ denote the $E$-channel SNR used by the iterative foreground calculation. Because the $A$ and $E$ sensitivities are nearly equal, this joint-channel threshold corresponds to $\rho_E\simeq4.8$. The iteration begins with sources that have instrument-only $\rho_E>4.8$. At each step, we estimate the PSD from the current residual, recalculate $\rho_E$, and subtract sources with $\rho_E\geq4.8$ at their injected parameters. The iteration stops when no new source is selected, after which the SNRs are evaluated once more with the converged $S_{\rm th}(f)$. The calculation uses 1024-bin local waveforms with a spacing of $1/T$. The final $0$--$10\,\mathrm{mHz}$ population contains 4150 sources.

\noindent\textit{2. Search PSD $S_{\rm search}^{(r,b)}(f)$.} We estimate a separate $S_{\rm search}^{(r,b)}(f)$ for each band and round. Round one uses the original data, and later rounds use the residual from the preceding round. Down-sampling by 3375 gives 9344 samples at a cadence of $3375\,\mathrm{s}$. The $A$-channel Welch estimate uses 50-sample segments ($168750\,\mathrm{s}$), a 25-sample overlap, a Tukey window with $\alpha=0.2$, one-sided density normalization, and the mean of 372 segment periodograms. The resulting $S_{\rm search}^{(r,b)}(f)$ weights both the $A$ and $E$ channels and remains fixed within band $b$ and round $r$. Its positive finite Welch samples are spaced by $5.9259\times10^{-6}\,\mathrm{Hz}$ over $0$--$1.4815\times10^{-4}\,\mathrm{Hz}$. We interpolate $\log S_{\rm search}^{(r,b)}$ with a piecewise cubic Hermite polynomial onto the real-FFT frequency grid used in the search. Thus, $S_{\rm search}^{(r,b)}(f)$ follows the decreasing residual foreground between rounds without changing during a single optimization.

\noindent\textit{3. Final-residual PSD $S_{\rm res}(f)$.} We obtain $S_{\rm res}(f)$ from the data remaining after the fourth search-and-subtraction round and use it only for the final diagnostic in Figure~\ref{fig:smoothres2}.

\section{RESULTS}
\label{section:RESULT}

\subsection{Candidate Matching}
\label{section:candidate matching}

To quantify candidate-side reliability and injection-side completeness, each recovered candidate must be associated with at most one injected source. We combine the candidates from all four search rounds in each $10^{-4}\,\mathrm{Hz}$ band and compare them with a reference catalog containing 5268 injections with instrument-noise SNRs above 4.8. Bidirectional matching against this catalog can therefore also confirm genuine sources outside the foreground-inclusive detectable population. To limit the waveform comparisons, we first retain candidate--injection pairs satisfying $|f_{\rm inj}-f_{\rm cand}|<10/T$ and then rank those pairs by their fitting factor.

For a candidate waveform $h$ and an injected waveform $s$, the fitting factor determines whether the two represent the same recovered signal. Using the time-domain inner product derived after Equation~\eqref{eq:innerproduct}, whose common factor cancels upon normalization, we calculate
\begin{equation}
\begin{aligned}
    \mathrm{FF}(h,s)
    &\equiv \frac{(h|s)_A}{\sqrt{(h|h)_A(s|s)_A}} \\
    &\simeq \frac{\sum_n h_A(t_n)s_A(t_n)}
    {\sqrt{\sum_n h_A^2(t_n)\sum_n s_A^2(t_n)}}.
\end{aligned}
\end{equation}
from the full $A$-channel time series of each candidate--injection pair. The resulting value supplies a uniform matching statistic for the catalog.

We then apply a bidirectional-best matching rule. For candidate $i$, let $j_*(i)$ be the injection with the largest FF. For injection $j$, let $i_*(j)$ be the candidate with the largest FF. We confirm a pair $(i,j)$ only if $j=j_*(i)$, $i=i_*(j)$, and $\mathrm{FF}_{ij}>0.9$. This rule gives a one-to-one catalog using the fitting factors already computed.

The two catalog measures answer different questions. Let $N_{\rm cand}$ and $N_{\rm conf}$ denote the numbers of reported candidates and confirmed pairs. The \emph{confirmation fraction}
\begin{equation*}
 P_{\rm conf}=\frac{N_{\rm conf}}{N_{\rm cand}}
\end{equation*}
asks what fraction of the reported candidates have a confirmed match in the reference injection pool. For this one-to-one catalog, we use it as the candidate-side measure of reliability.

The \emph{recovery fraction}
\begin{equation*}
 C_{\rm rec}=\frac{N_{\rm rec}}{N_{\rm det}}
\end{equation*}
gives the fraction of a specified detectable injection population that is uniquely recovered. Here $N_{\rm det}$ is the size of the benchmark detectable catalog defined using $S_{\rm th}(f)$, and $N_{\rm rec}$ is the number of its members in confirmed pairs. We identify these members by equality of all eight injected parameters, preserving source identity. Together, $P_{\rm conf}$ and $C_{\rm rec}$ quantify candidate-side reliability and injection-side completeness. Figures~\ref{fig:FFwithfreqq2} and \ref{fig:Falsediswithfreq2} present the candidate-side and injection-side views, respectively.

\subsection{Search Performance}

The threshold hierarchy and its nominal statistical significance were established in Section~\ref{section:threshold hierarchy}. We now evaluate the realized search in terms of candidate-side reliability, injection-side completeness, computational cost, and the final residual.

\begin{figure}[htbp]
\includegraphics[width=1\linewidth]{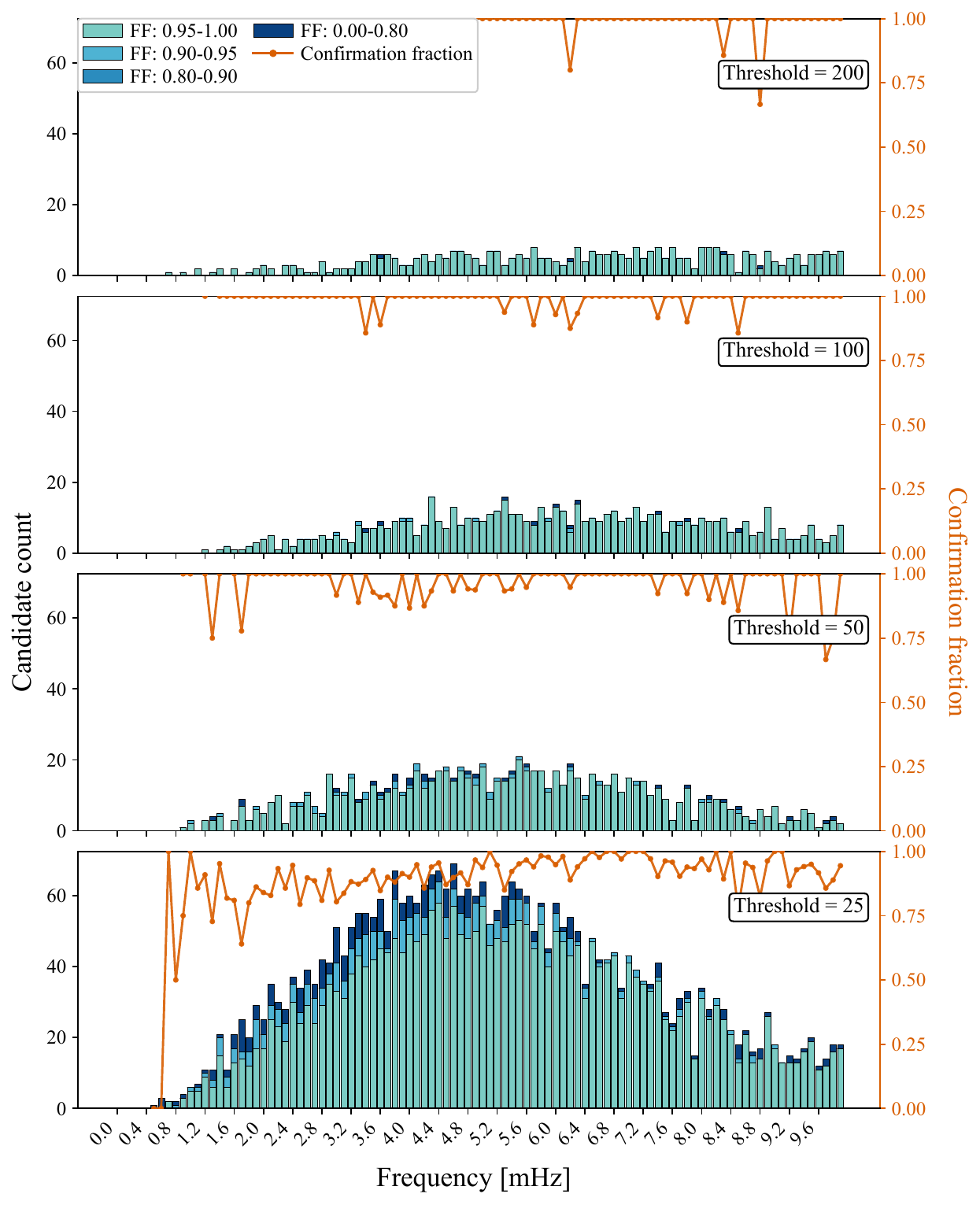}
\caption{\label{fig:FFwithfreqq2}\raggedright Candidate counts and candidate-side confirmation fractions by frequency band in the four search rounds. The stacked colors partition candidates by fitting-factor range, and the orange curves show $P_{\rm conf}$. Confirmed pairs satisfy the bidirectional-best rule and $\mathrm{FF}>0.9$.}
\end{figure}

Figure \ref{fig:FFwithfreqq2} shows the candidate-side results: the stacked bars separate candidates by fitting-factor range, while the orange curve gives the confirmation fraction in each frequency band. Across the four rounds, 4309 candidates pass the $\mathcal F$-statistic thresholds; 864 of them lie in the tapered transition regions outside the nominal bands and are therefore excluded from the plotted catalog, leaving 3445 candidates for matching. Of these, 3157 form bidirectional-best pairs with $\mathrm{FF}>0.9$, so the aggregate confirmation fraction is $P_{\rm conf}=3157/3445=91.6\%$.

The panels show that lowering the threshold from 200 to 25 substantially increases the candidate yield, with the largest per-band counts occurring around $4$--$6\,\mathrm{mHz}$ in the final round. The first three panels are dominated by the two $\mathrm{FF}>0.9$ components, and their confirmation fractions remain close to unity in most populated bands. In the final panel, the $\mathrm{FF}<0.9$ components become visibly thicker and the confirmation fraction varies more strongly, particularly in sparsely populated edge bands. Thus, most unmatched candidates enter through the lowest-threshold pass, which gains sensitivity to weak signals at the cost of admitting more confused and residual features.

\begin{figure}[htbp]
\includegraphics[width=1\linewidth]{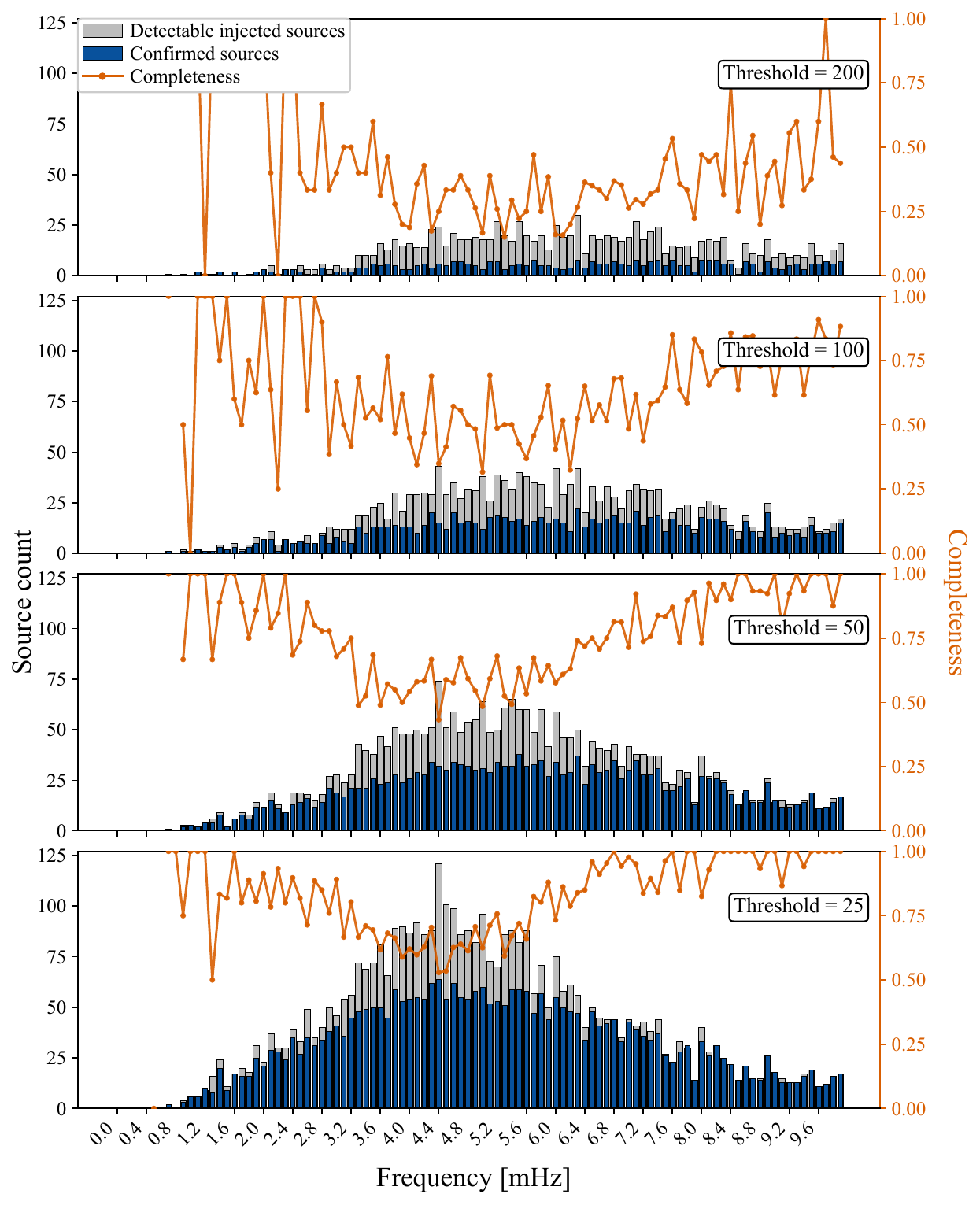}
\caption{\label{fig:Falsediswithfreq2}\raggedright Injection counts and injection-side recovery fractions by frequency band in the four search rounds. Gray bars show the detectable injections at the indicated threshold, blue bars show their recovered subset, and orange curves show $C_{\rm rec}$. Matches satisfy the bidirectional-best rule and $\mathrm{FF}>0.9$.}
\end{figure}

Figure \ref{fig:Falsediswithfreq2} gives the complementary injection-side view. The gray bars show the detectable injections associated with each round's threshold, the blue bars show the recovered subset, and the orange curves give their ratio. As the threshold is lowered, both populations expand most strongly in the source-rich $3$--$7\,\mathrm{mHz}$ region, with the largest counts around $4$--$6\,\mathrm{mHz}$. In the later rounds, the blue bars nearly fill the gray bars at higher frequencies and the recovery fraction approaches unity. Around $4$--$6\,\mathrm{mHz}$, however, a visible gap remains between the two bars even in the final panel, showing that source confusion continues to limit recovery where the injected population is densest.

At the final detectability threshold, 3081 of the 4150 injections defined as detectable using $S_{\rm th}(f)$ are uniquely recovered, giving $C_{\rm rec}=3081/4150=74.2\%$. The search also recovers 76 genuine sources beyond this strictly detectable population, bringing the total number of confirmed matches to 3157. The final ratio uses the full-catalog counts, while the individual panels of Figure~\ref{fig:Falsediswithfreq2} show the populations associated with each threshold. Taken together, the panels illustrate how subtraction and threshold reduction expose additional sources, while the final completeness remains limited in the densest frequency region.

Table~\ref{tab:catalog-counts} summarizes these populations, candidate counts, and performance fractions.

\begin{table}[htbp]
\caption{\label{tab:catalog-counts}Summary of catalog counts and fractions.}
\begin{ruledtabular}
\small
\setlength{\tabcolsep}{1pt}
\renewcommand{\arraystretch}{1.12}
\begin{tabular}{ccccc}
\shortstack{Matching\\reference} &
\shortstack{Detectable\\benchmark\\$N_{\rm det}$} &
\shortstack{Above\\threshold\\candidates} &
\shortstack{Transition\\region\\candidates} &
\shortstack{Reported\\candidates\\$N_{\rm cand}$} \\
\hline
5268 & 4150 & 4309 & 864 & 3445 \\
\hline
\noalign{\vskip3pt}
\shortstack{Confirmed\\matches\\$N_{\rm conf}$} &
\shortstack{Recovered\\benchmark\\$N_{\rm rec}$} &
\shortstack{Confirmed\\outside\\benchmark} &
\shortstack{Confirmation\\$P_{\rm conf}$} &
\shortstack{Recovery\\$C_{\rm rec}$} \\
\hline
3157 & 3081 & 76 & $91.6\%$ & $74.2\%$ \\
\end{tabular}
\end{ruledtabular}
\end{table}

The search was run on one node with two Intel Xeon Gold 6330 processors and 56 physical CPU cores. With up to 56 parallel processes, the full pipeline took approximately 160 minutes of wall time and 98.4 core-hours. This includes the four coarse-search rounds, PSD updates, fine searches, waveform reconstruction, and iterative subtraction. It excludes data generation, plotting, post-processing of the result statistics, and construction of $S_{\rm th}(f)$. The main acceleration comes from the FFT, heterodyne down-sampling, fast waveform generation, and the two-dimensional lattices in the three fiducial-chirp-mass layers.

\begin{figure}[htbp]
\includegraphics[width=1\linewidth]{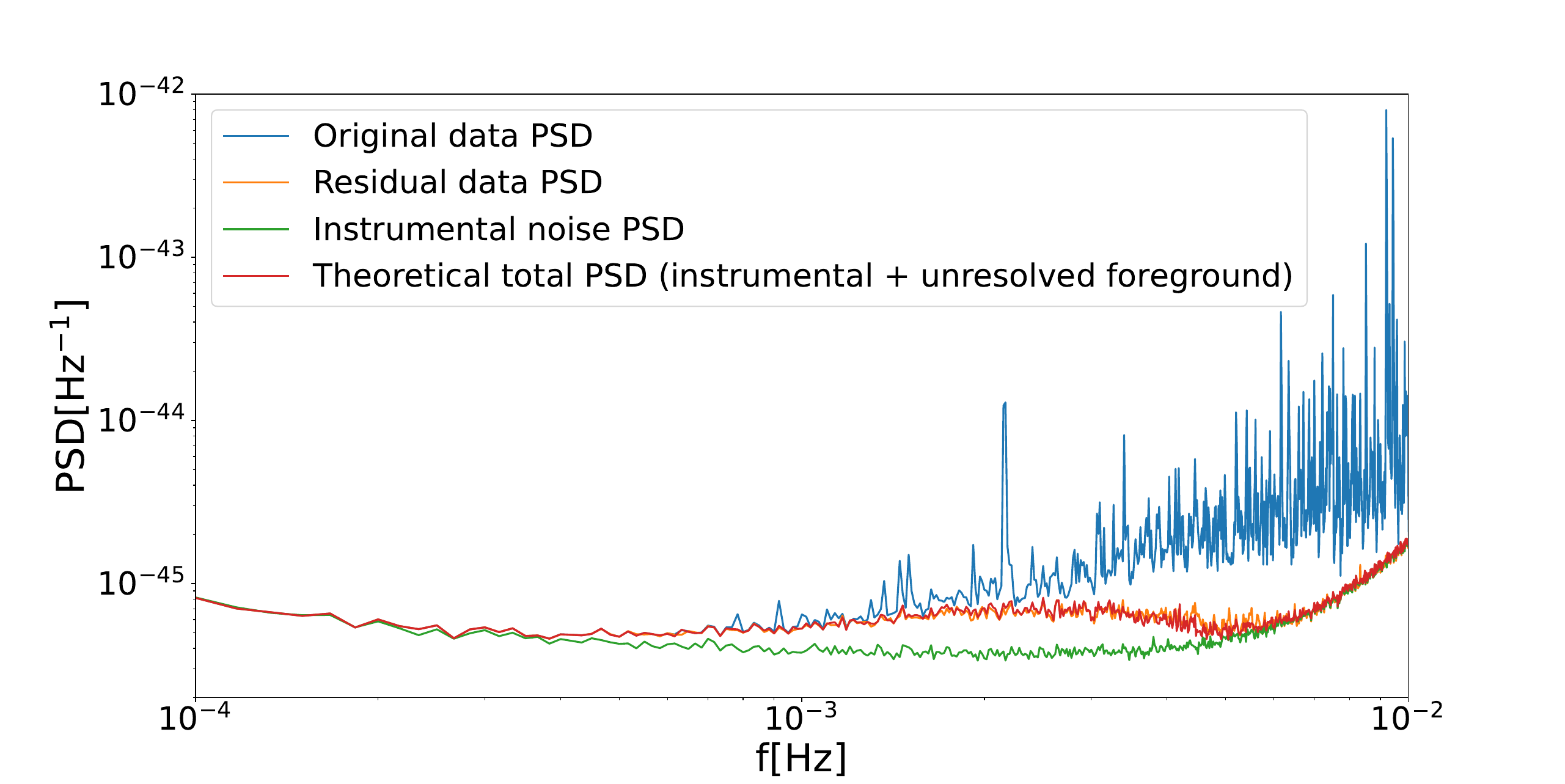}
\caption{\raggedright PSDs of the original data, the final search residual $S_{\rm res}(f)$, instrumental noise, and the theoretical PSD $S_{\rm th}(f)$ after four search rounds.}
\label{fig:smoothres2}
\end{figure}

Figure \ref{fig:smoothres2} compares the original data PSD, $S_{\rm res}(f)$, and $S_{\rm th}(f)$. After four search rounds, $S_{\rm res}(f)$ is close to $S_{\rm th}(f)$, showing that iterative subtraction removes most of the resolvable foreground. At the higher-frequency end, however, $S_{\rm res}(f)$ still contains several narrow peaks. In tests using only one coarse-search chirp-mass layer, these residual peaks increase substantially relative to the three-layer search. This comparison suggests that even the three-layer approximation can initialize a small number of fine searches in the basins of biased local maxima, thereby degrading the recovery of some signals. A finer coarse-search chirp-mass layering may reduce this effect.

\subsection{Comparison with Previous Work}

To place the present results in context, Table~\ref{tab:compare} summarizes representative Galactic-binary searches and identifies each study by its authors and citation. The columns $T_{\rm obs}$ and $f_{\rm search}$ denote the observation duration and searched frequency interval. Because the studies use different data sets, source-selection rules, and computing resources, the table provides context rather than a direct ranking.

We use the completeness $C_{\rm rec}$ and reliability $P_{\rm conf}$ defined in Section~\ref{section:candidate matching}. Some studies call the candidate-side quantity a ``detection rate''; we retain the term confirmation fraction to distinguish it from injection recovery.

\begin{table*}[!t]
\caption{\label{tab:compare}Summary of representative Galactic-binary searches. $C_{\rm rec}$ is the injection-side recovery fraction, and $P_{\rm conf}$ is the candidate-side confirmation fraction. Parentheses in the final column give the SNR search or catalog threshold when the cited study reports one for the listed result.}
\begin{ruledtabular}
\setlength{\tabcolsep}{4pt}
\begin{tabular}{ccccc}
Study & \shortstack{$T_{\rm obs}$\\$[\mathrm{yr}]$} & \shortstack{$f_{\rm search}$\\$[\mathrm{mHz}]$} & $C_{\rm rec}$ & $P_{\rm conf}$\\
\hline
Xu \& Hu (this work) & $1$ & $0$--$10$ & $74.2\%$ & $91.6\%\ (\mathrm{SNR}_{AE}>6.8)$\\
Lackeos \textit{et al.}~\cite{Lackeos:2023eub} & $1$ & -- & -- & $79\%$\\
Zhang \textit{et al.}~\cite{Zhang:2021htc} & $2$ & $0.1$--$15$ & -- & $84.28\%\ (\mathrm{SNR}>7)$\\
Gao \textit{et al.}~\cite{Gao:2023oen} & $2$ & $0.1$--$15$ & -- & $77\%\ (\mathrm{SNR}\geq15)$\\
Lu \textit{et al.}~\cite{Lu:2022ywf} & $2$ & $0.1$--$15$ & -- & $85.2\%\ (\mathrm{SNR}_{X}>7)$\\
Zhang \textit{et al.}~\cite{Zhang:2025vya} & $2$ & $0.1$--$15$ & -- & $83.23\%\ (\mathrm{SNR}>7)$\\
Littenberg \& Cornish~\cite{Littenberg:2023xpl} & $1$ & $0.03$--$23$ & -- & $\sim75\%$\\
Gao \textit{et al.}~\cite{Gao:2025bxg} & $2$ & $0.09$--$15$ & -- & $63.2\%\ (\mathrm{SNR}>7)$\\
\end{tabular}
\end{ruledtabular}
\end{table*}

Only fractions that match these definitions are placed in the $C_{\rm rec}$ and $P_{\rm conf}$ columns. The SNR values in the final column have been reduced to a common presentation, but their roles are not identical. Zhang \textit{et al.} (2021), Gao \textit{et al.} (2023), and Zhang \textit{et al.} (2025) use GBSIEVER (Galactic Binary Separation by Iterative Extraction and Validation using Extended Range), an iterative search-and-subtraction pipeline, with an SNR threshold near 7 to terminate or delimit the search. For Gao \textit{et al.} (2023), the table instead lists the explicitly thresholded subset for which $P_{\rm conf}=77\%$ at $\mathrm{SNR}\geq15$, rather than the unthresholded full-catalog value of 58\%. Lu \textit{et al.} apply a final single-X-channel requirement $\mathrm{SNR}_{X}>7$; their preceding coarse and fine thresholds, $2\mathcal F=30$ and 204, correspond to SNRs of approximately 5.1 and 14.1, respectively. Gao \textit{et al.} (2025) use $\mathcal F>53$, which they convert to $\mathrm{SNR}>7$. The two Zhang catalogs also apply frequency-dependent cuts in SNR and the cross-validation coefficient $R_{ee}$, defined as the maximum normalized waveform correlation between a source identified in the primary search and the sources identified in an independent secondary search with a different $\dot f$ range.

For Lackeos \textit{et al.} and Littenberg and Cornish, the reported reliability fractions are selected by posterior catalog criteria rather than by a common SNR threshold, so the table does not attach an SNR condition to those entries. Lackeos \textit{et al.} require catalog evidence above 0.5, a posterior-support measure for the presence of a catalog entry, and define a catalog--injection match by $M_{ij}>0.8$, where $M_{ij}$ is the normalized noise-weighted waveform overlap between catalog waveform $i$ and injected waveform $j$. Although they tabulate matched-source counts above several SNR values, they do not give the corresponding total candidate counts needed to reconstruct an SNR-conditioned reliability. Littenberg and Cornish use a transdimensional, or reversible-jump, MCMC sampler, in which the number of modeled Galactic binaries can change between posterior samples \cite{Littenberg:2023xpl}. Their posterior catalog occupancy $z>0.9$ requires a source associated with a catalog entry to be present in more than 90\% of the samples, together with waveform match $m>0.9$. Here, occupancy is the fraction of posterior samples in which the catalog source is present. Because the studies use different selection criteria, their reported reliability values do not constitute a fully like-for-like comparison.

Within these limitations, the candidate-side result of this work is strong: $P_{\rm conf}=91.6\%$ is higher than every other candidate-side fraction listed in Table~\ref{tab:compare}, whose reported values range from 63.2\% to 85.2\% at their respective operating points. At the same time, among the studies listed here, our search is the only one that reports a full-band, one-to-one injection-side quantity, $C_{\rm rec}=74.2\%$, for an explicitly defined detectable population with $\mathrm{SNR}_{AE}>6.8$ based on $S_{\rm th}(f)$. Several comparison studies show injection counts by frequency bin, discuss missed sources, or define an injection pool for candidate matching, but none reports the corresponding unique recovered-injection numerator over a stated full detectable denominator. The table therefore supports the conclusion that our catalog combines comparatively high reliability with a directly quantified completeness, while it still does not support a like-for-like claim of superior completeness.

Computing times are also difficult to compare directly. Our search took $2.67\,\mathrm{h}$ of wall time and $98.4\,\mathrm{core\,h}$ in total for the complete $0$--$10\,\mathrm{mHz}$ pipeline. Zhang \textit{et al.} (2021) report less than 15 hours on one 2.3-GHz core for one $0.02\,\mathrm{mHz}$ band and one PSO run. Gao \textit{et al.} (2023) report 91.1 hours for a complete accelerated search, but do not specify the hardware or whether this is wall time or processor time. Lu \textit{et al.} report about 72 hours for template-bank construction, less than 24 hours for the all-band coarse search on one 3-GHz core, and about 7 hours per clustered template for the fine search. Zhang \textit{et al.} (2025) report 22600 core-hours at the Texas Advanced Computing Center (TACC) and 30588 core-hours on a Chinese Academy of Sciences (CAS) cluster for their primary and secondary searches combined. Their longest individual tasks took 18 and 75 minutes of wall time. Lackeos \textit{et al.} do not report a comparable full-search runtime. Although these heterogeneous scopes and platforms preclude a controlled speedup factor, the comparison places our result in a favorable efficiency regime: it completes an end-to-end, wide-band search in a few hours, with substantially lower reported wall time or total core-hour cost than several full or multistage searches in the table. The combination of high candidate reliability and moderate end-to-end cost is therefore the main comparative advantage of the present pipeline.

\subsection{Parameter-Recovery Results}

We assess parameter recovery with the confirmed candidate--injection pairs counted in Figure~\ref{fig:FFwithfreqq2}. For a parameter $x$, let $x$ denote its injected value and $\hat{x}$ the recovered best-fit value returned by the search; the signed parameter error is $\Delta x=\hat{x}-x$. In particular, $\Delta f\equiv\hat f_0-f_0$ denotes the error in the source reference frequency. These best-fit values are point estimates rather than summaries of posterior distributions. The frequency and frequency-derivative errors are expressed in units of the corresponding Fourier resolutions:
\begin{equation}
    \delta_f=T\Delta f,\qquad
    \delta_{\dot f}=T^2\Delta\dot f,
\end{equation}
where $T=1\,\mathrm{yr}$. This normalization makes the two errors dimensionless and comparable in units of their respective Fourier resolutions. For the amplitude, we use $\Delta\log_{10}\mathcal A=\log_{10}(\hat{\mathcal A}/\mathcal A)$. The longitude error is mapped to the shortest $2\pi$-periodic interval. The fundamental periods of $\phi_0$ and $\psi$ are $2\pi$ and $\pi$. In addition, the amplitude coefficients in Equation~\eqref{eq:SingleE} show that the waveform is invariant under the joint transformation $(\phi_0,\psi)\mapsto(\phi_0+\pi,\psi+\pi/2)$. We fold the phase and polarization errors over this joint equivalence. We also use the mirror-folded latitude error $\Delta\beta_{\rm mir}=|\hat\beta|-|\beta|$. The inclination error is $\Delta\iota=\hat\iota-\iota$.

The parameter-error distributions are shown as normalized histograms and kernel-density estimates. The black dotted line marks the median. The red dash--dotted and orange dashed lines enclose the central 50\% and 90\% intervals. These intervals summarize the full set of confirmed sources; they are not posterior intervals for individual sources. Table~\ref{tab:parameter-errors} lists the numerical values.

\begin{table*}[htbp]
\caption{Medians and central 50\% and 90\% intervals of the errors in the recovered parameters for the confirmed pairs. Frequency and frequency derivative are given in units of $1/T$ and $1/T^2$; angles are in radians. The latitude error is folded over the mirror symmetry.}
\label{tab:parameter-errors}
\begin{ruledtabular}
\begin{tabular}{clccc}
Class & Error variable & Median & Central 50\% interval & Central 90\% interval \\
\hline
Intrinsic & $\delta_f=T\Delta f$ & $-0.076$ & $[-0.364,\ 0.082]$ & $[-1.186,\ 0.291]$ \\
          & $\delta_{\dot f}=T^2\Delta\dot f$ & $0.104$ & $[-0.146,\ 0.724]$ & $[-0.557,\ 2.374]$ \\
          & $\Delta\lambda$ & $6.16\times10^{-4}$ & $[-0.00650,\ 0.00866]$ & $[-0.03192,\ 0.03572]$ \\
          & $\Delta\beta_{\rm mir}$ & $0.00775$ & $[-0.0203,\ 0.0608]$ & $[-0.0957,\ 0.2043]$ \\
\hline
Extrinsic & $\Delta\log_{10}\mathcal A$ & $0.0695$ & $[0.00749,\ 0.15906]$ & $[-0.0551,\ 0.3306]$ \\
          & $\Delta\iota$ & $0.00210$ & $[-0.166,\ 0.164]$ & $[-0.682,\ 0.673]$ \\
          & $\Delta\phi_0$ & $0.0348$ & $[-0.497,\ 0.605]$ & $[-2.226,\ 1.933]$ \\
          & $\Delta\psi$ & $-0.0383$ & $[-0.274,\ 0.172]$ & $[-1.024,\ 1.101]$ \\
\end{tabular}
\end{ruledtabular}
\end{table*}

\subsubsection{Intrinsic parameters}

\begin{figure*}[htbp]
\centering
\begin{subfigure}[t]{0.49\textwidth}
\centering
\includegraphics[width=\linewidth,trim=220 0 200 0,clip]{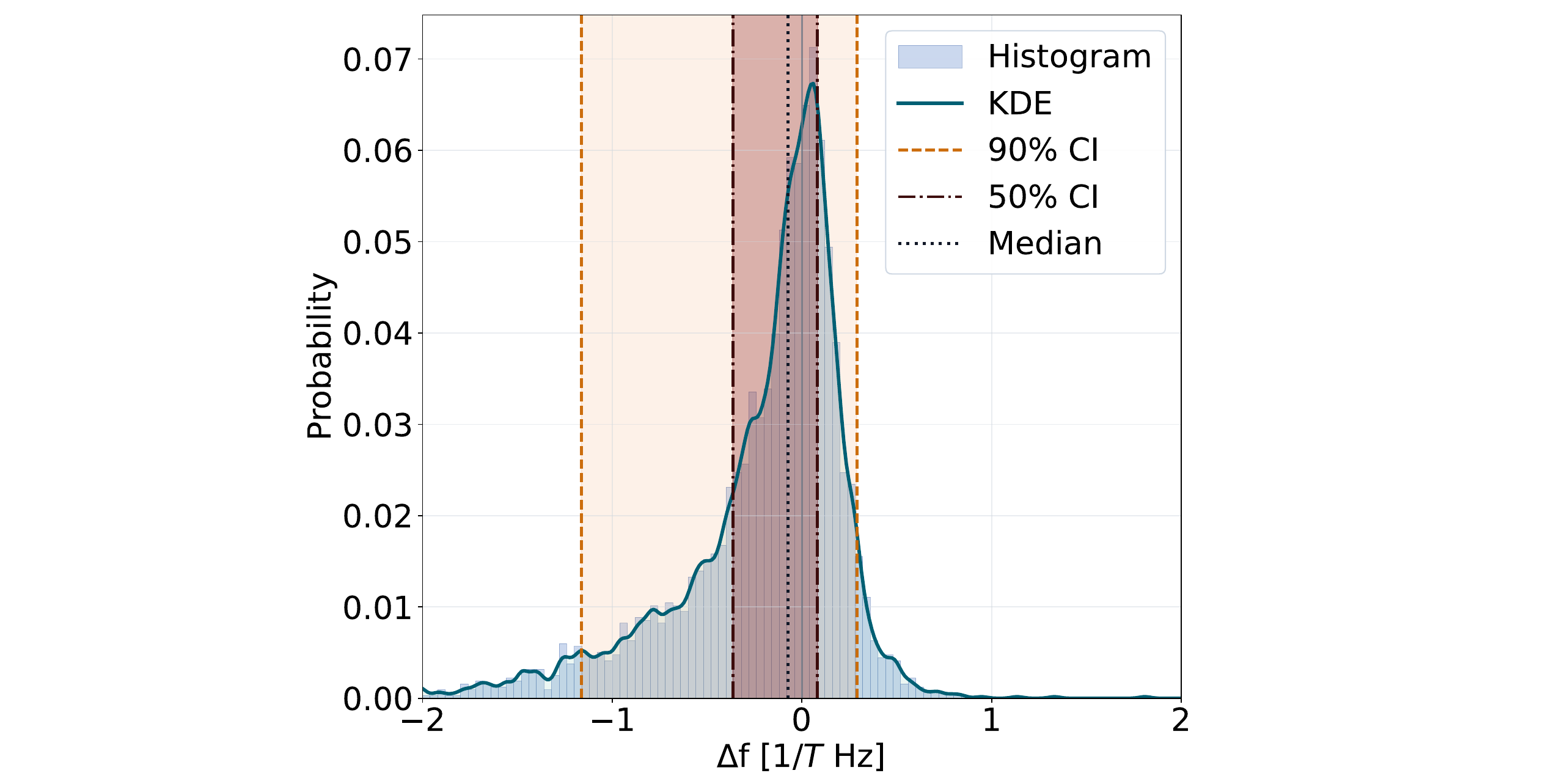}
\caption{Frequency error.}
\end{subfigure}\hfill
\begin{subfigure}[t]{0.49\textwidth}
\centering
\includegraphics[width=\linewidth,trim=220 0 200 0,clip]{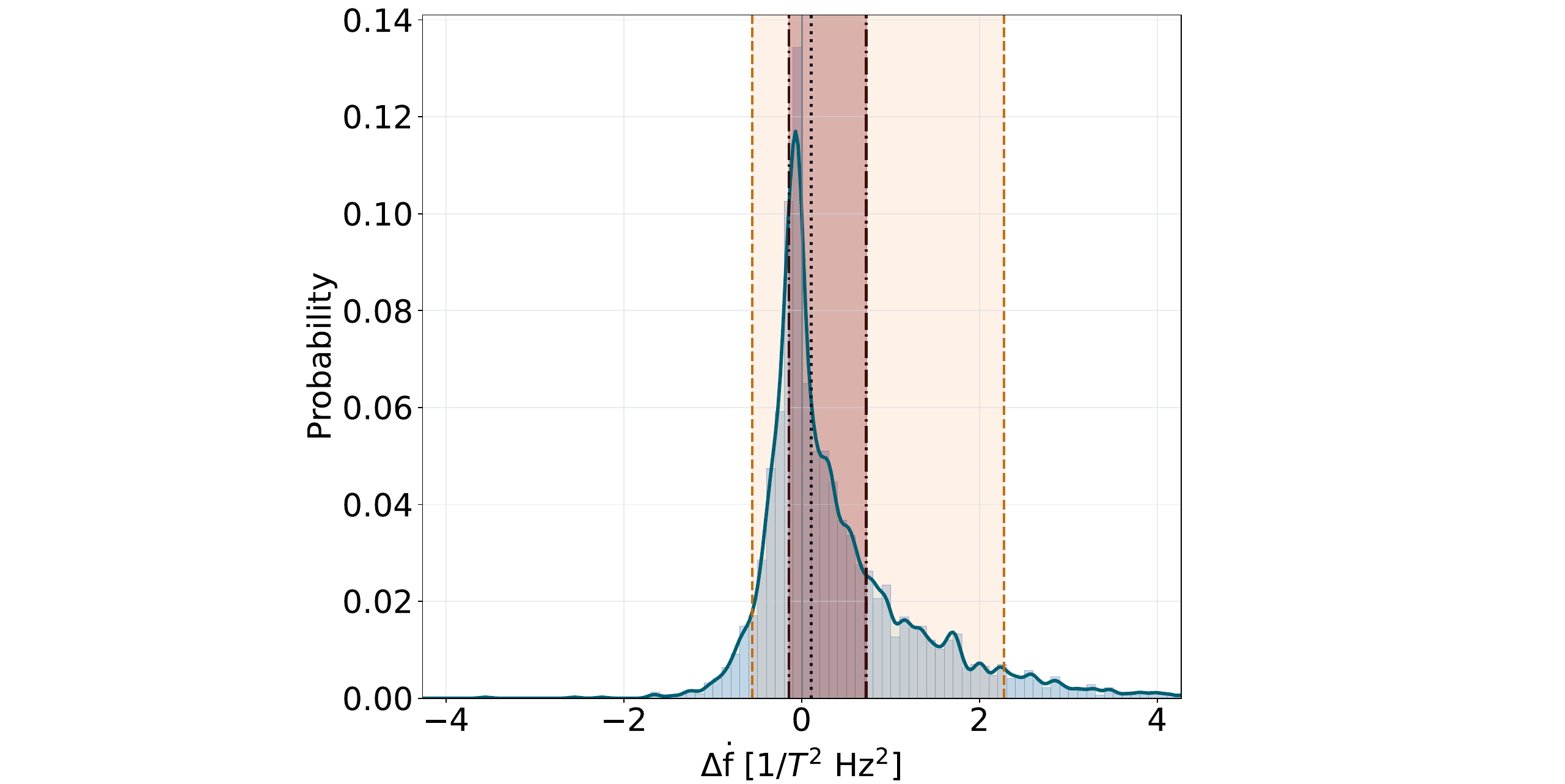}
\caption{Frequency-derivative error.}
\end{subfigure}

\begin{subfigure}[t]{0.49\textwidth}
\centering
\includegraphics[width=\linewidth,trim=220 0 200 0,clip]{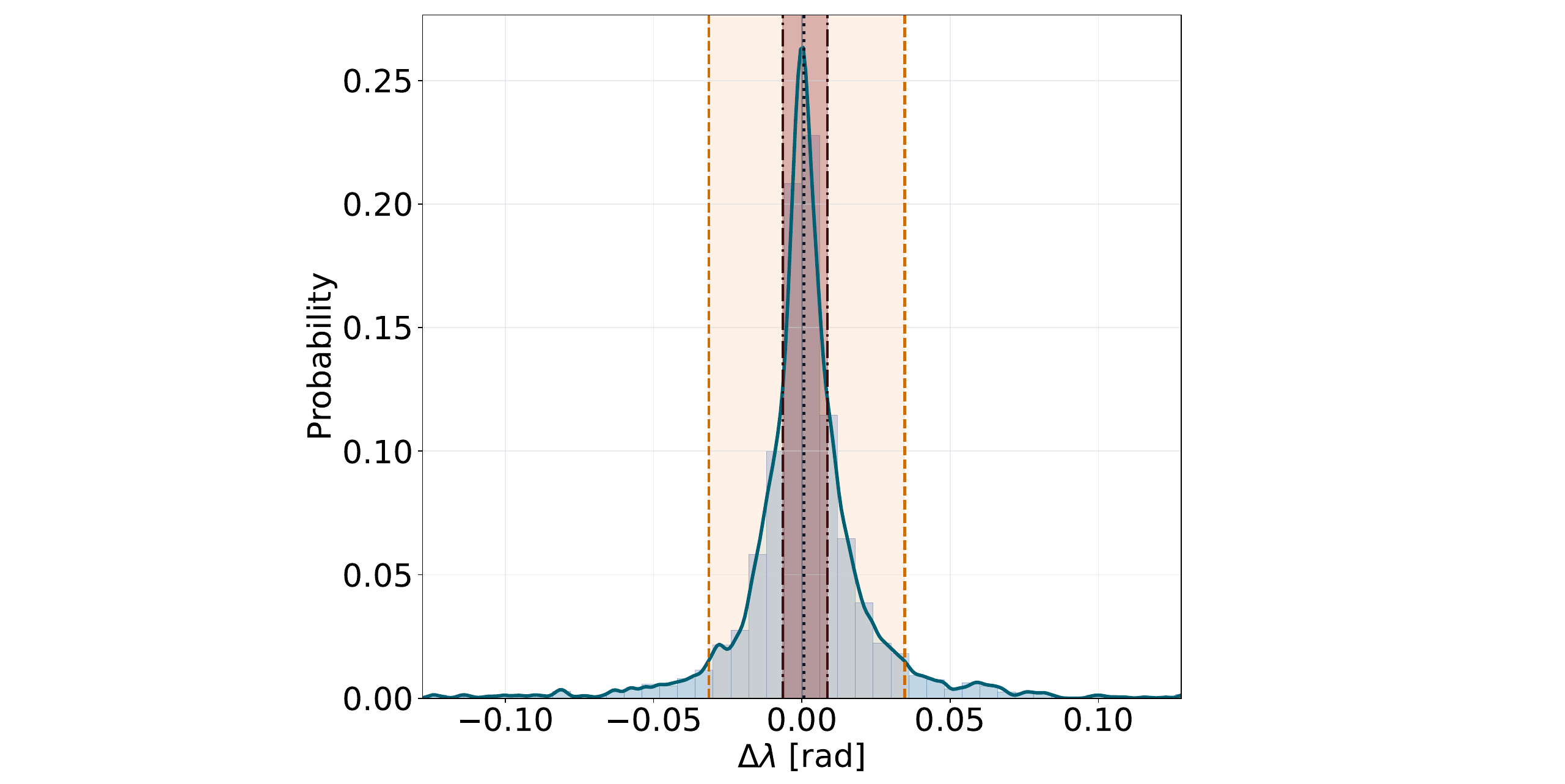}
\caption{Ecliptic-longitude error.}
\end{subfigure}\hfill
\begin{subfigure}[t]{0.49\textwidth}
\centering
\includegraphics[width=\linewidth,trim=220 0 200 0,clip]{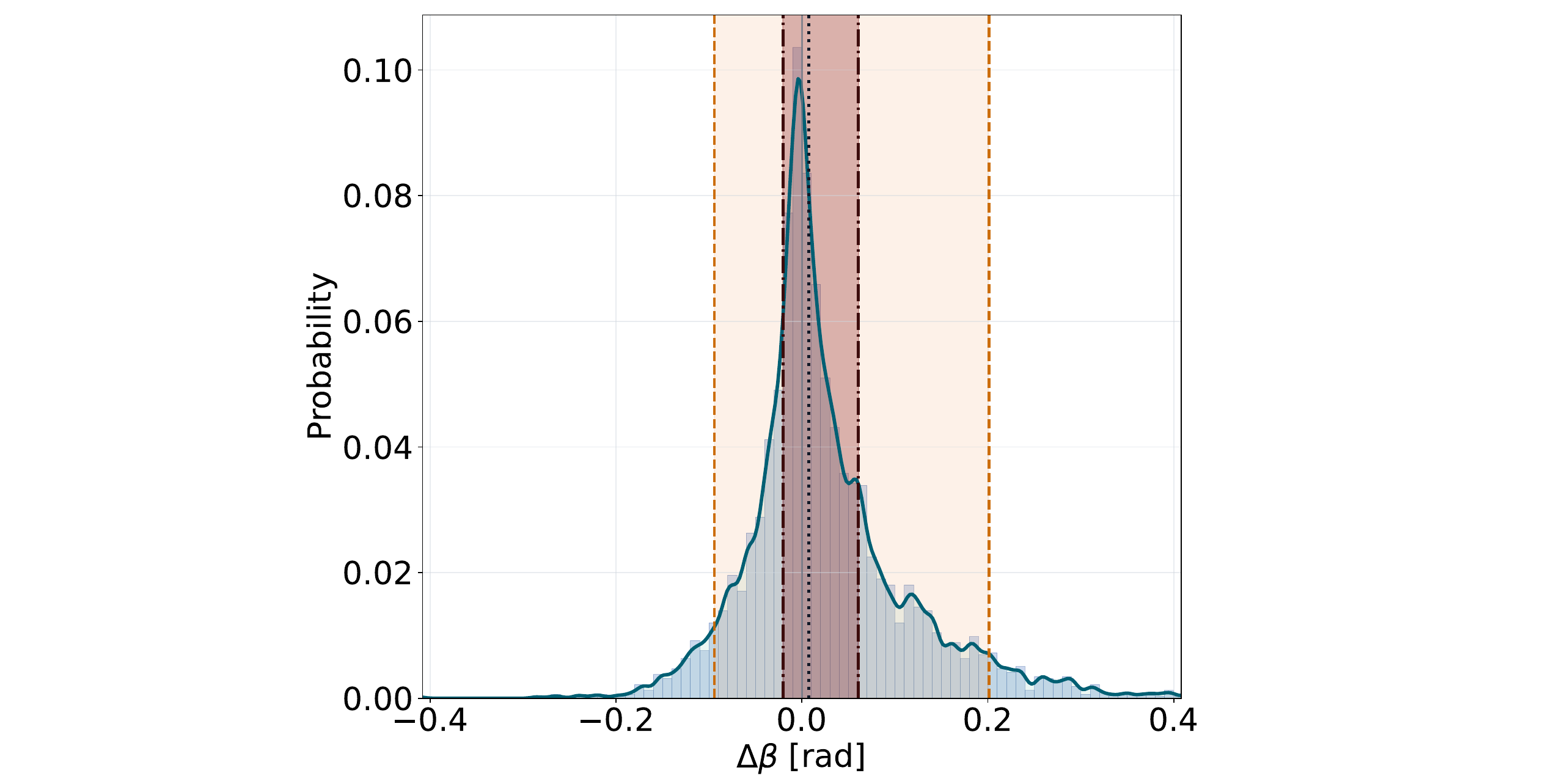}
\caption{Mirror-folded ecliptic-latitude error.}
\end{subfigure}
\caption{\label{fig:intrinsic-errors}\raggedright Errors in the recovered intrinsic parameters for the confirmed pairs. Black dotted lines mark the medians; red dash--dotted and orange dashed lines enclose the central 50\% and 90\% intervals.}
\end{figure*}

Figure~\ref{fig:intrinsic-errors} shows the errors in $f_0$, $\dot f$, $\lambda$, and $\beta$. The frequency errors are concentrated near zero: 92\% of the confirmed pairs have $|\Delta f|<1/T$, and 81\% have $|\Delta\dot f|<1/T^2$.

The $f_0$ and $\dot f$ errors have opposite asymmetric tails. Define the instantaneous frequency error at the observation midpoint as $\Delta f_{\rm mid}\equiv\Delta f+(T/2)\Delta\dot f$. Since the phase is mainly constrained near this midpoint,
\begin{equation}
T\Delta f_{\rm mid}=\delta_f+\frac{1}{2}\delta_{\dot f}\simeq0,
\qquad \delta_f\simeq-\frac{1}{2}\delta_{\dot f}.
\end{equation}
This anticorrelation explains the opposite skewness. For slowly evolving sources, the imposed lower bound $\dot f\geq0$ truncates the negative $\Delta\dot f$ tail and may introduce a small positive boundary bias.

After accounting for the latitude mirror symmetry, the sky-position errors are also concentrated near zero. As summarized in Table~\ref{tab:parameter-errors}, longitude is reconstructed more tightly and symmetrically than the mirror-folded latitude, whose error distribution has a broader positive tail.

\begin{figure*}[t]
\centering
\includegraphics[width=0.88\textwidth]{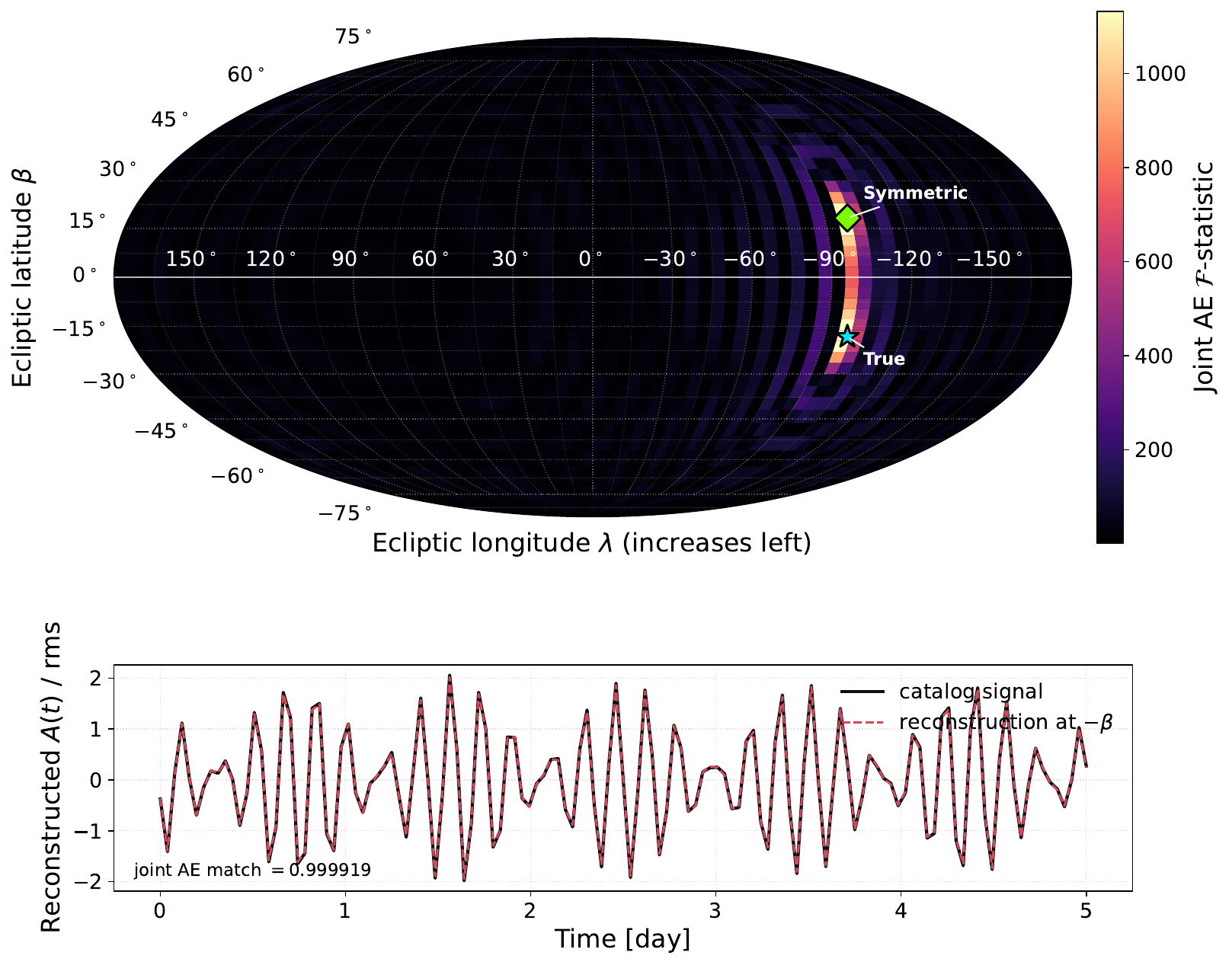}
\caption{\label{fig:beta-symmetry}\raggedright Ecliptic-latitude mirror degeneracy for one source. The joint-$AE$ $\mathcal F$-statistic has maxima at the true and reflected positions (top). The corresponding reconstructed waveforms have a joint-$AE$ fitting factor of 0.999919 (bottom).}
\end{figure*}

\subsubsection{Ecliptic-latitude mirror degeneracy}

Figure~\ref{fig:beta-symmetry} shows the ecliptic-latitude mirror degeneracy for one simulated source. We fix $f_0$ and $\dot f$ at their reference values and maximize the four amplitude coefficients at each sky position. The joint-$AE$ $\mathcal F$-statistic has two similar maxima, one at $(\lambda,\beta)$ and the other near $(\lambda,-\beta)$. This symmetry motivates the mirror-folded latitude error used above.

We generate two waveforms to compare the maxima. The first uses the catalog sky position and extrinsic parameters. The second uses the reflected sky position and the extrinsic parameters recovered at that maximum. Their joint-$AE$ fitting factor is 0.999919. Thus, the mirror solution can change the recovered sky position and extrinsic parameters while leaving the reconstructed waveform almost unchanged. The match in this example combines the $A$ and $E$ channels; the catalog-confirmation FF is calculated from the $A$ channel alone.

\begin{figure*}[t]
\centering
\begin{subfigure}[t]{0.49\textwidth}
\centering
\includegraphics[width=\linewidth,trim=220 0 200 0,clip]{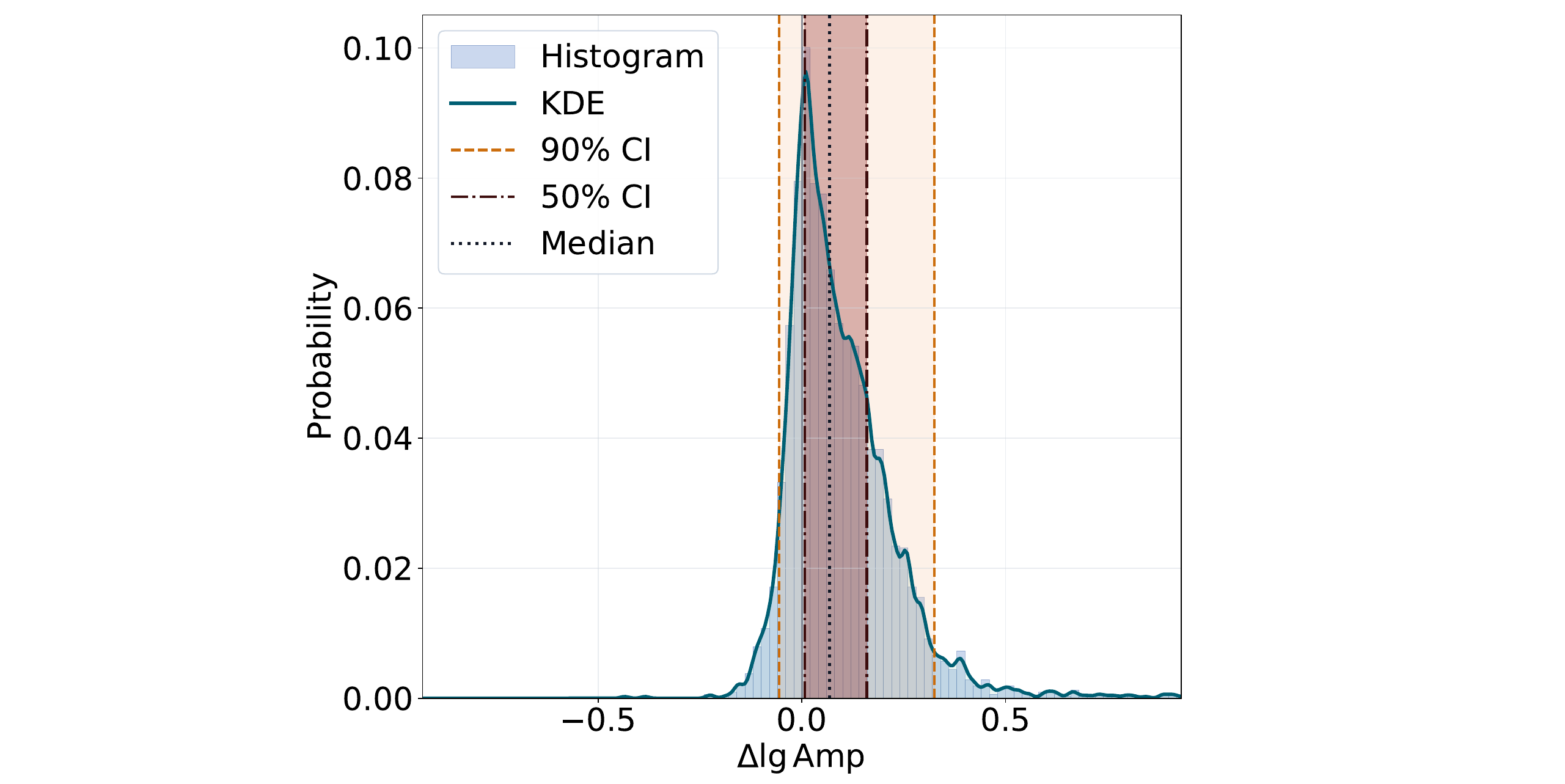}
\caption{Logarithmic amplitude error.}
\end{subfigure}\hfill
\begin{subfigure}[t]{0.49\textwidth}
\centering
\includegraphics[width=\linewidth,trim=220 0 200 0,clip]{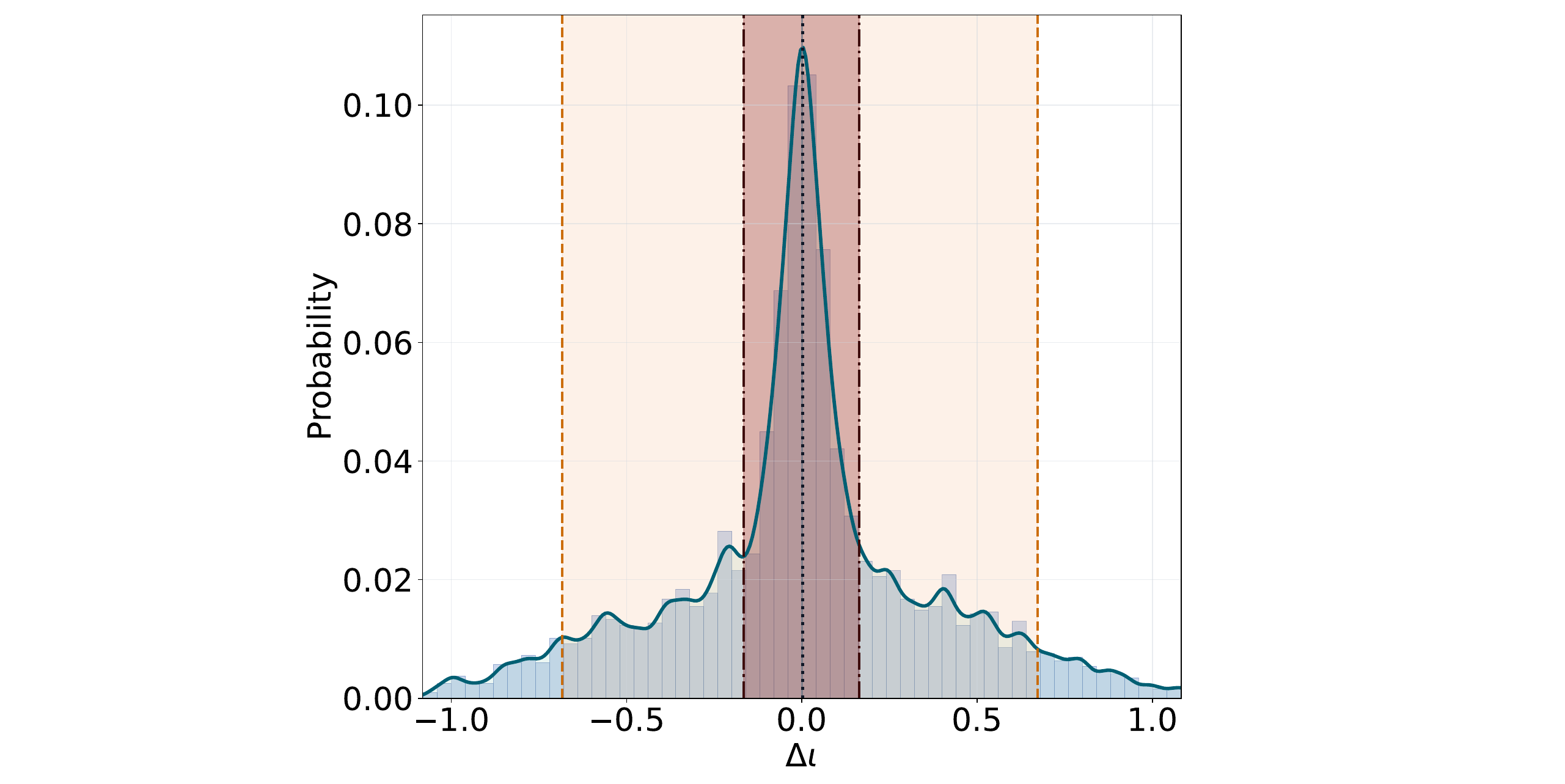}
\caption{Inclination error.}
\end{subfigure}

\begin{subfigure}[t]{0.49\textwidth}
\centering
\includegraphics[width=\linewidth,trim=220 0 200 0,clip]{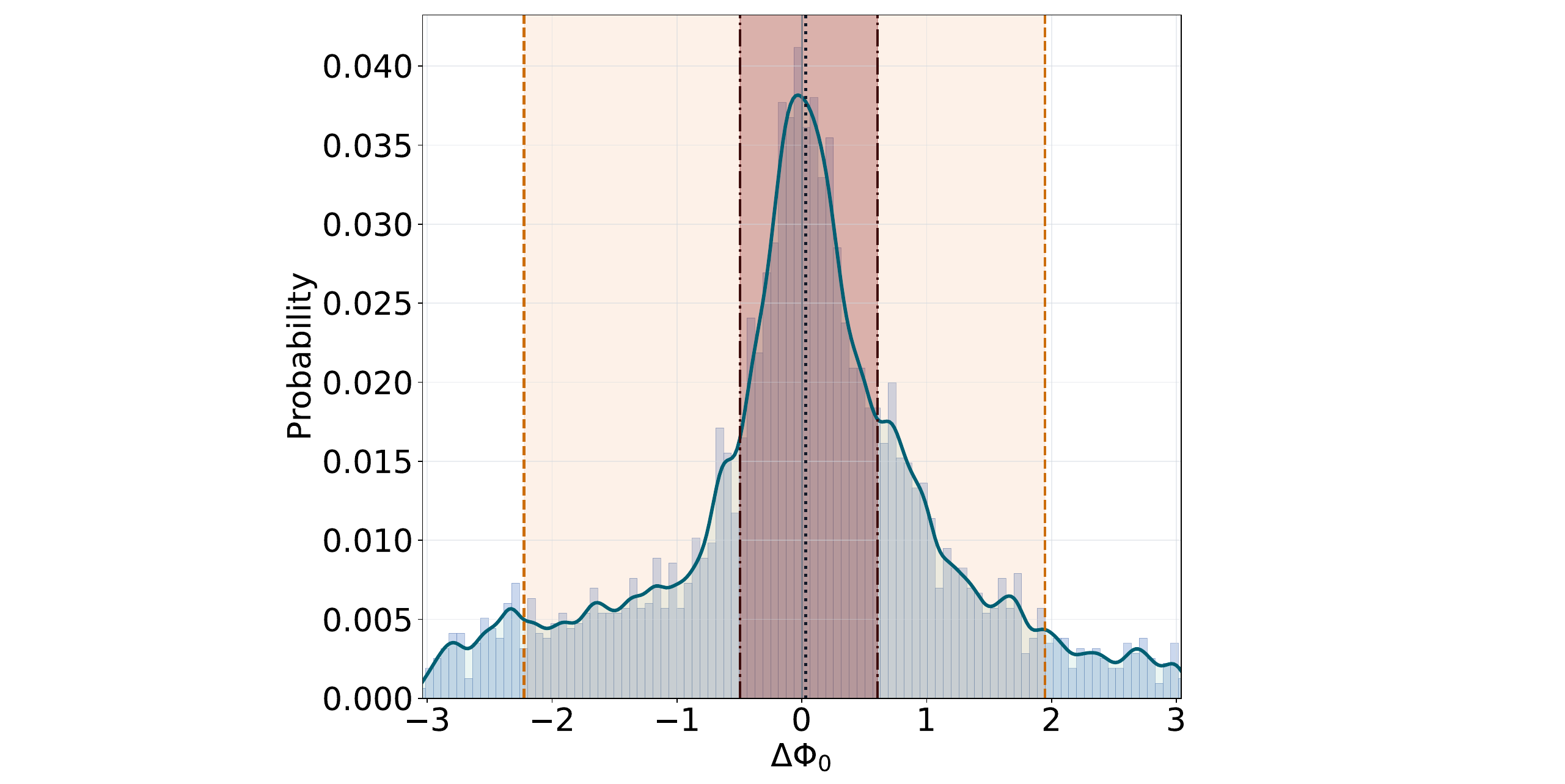}
\caption{Initial-phase error.}
\end{subfigure}\hfill
\begin{subfigure}[t]{0.49\textwidth}
\centering
\includegraphics[width=\linewidth,trim=220 0 200 0,clip]{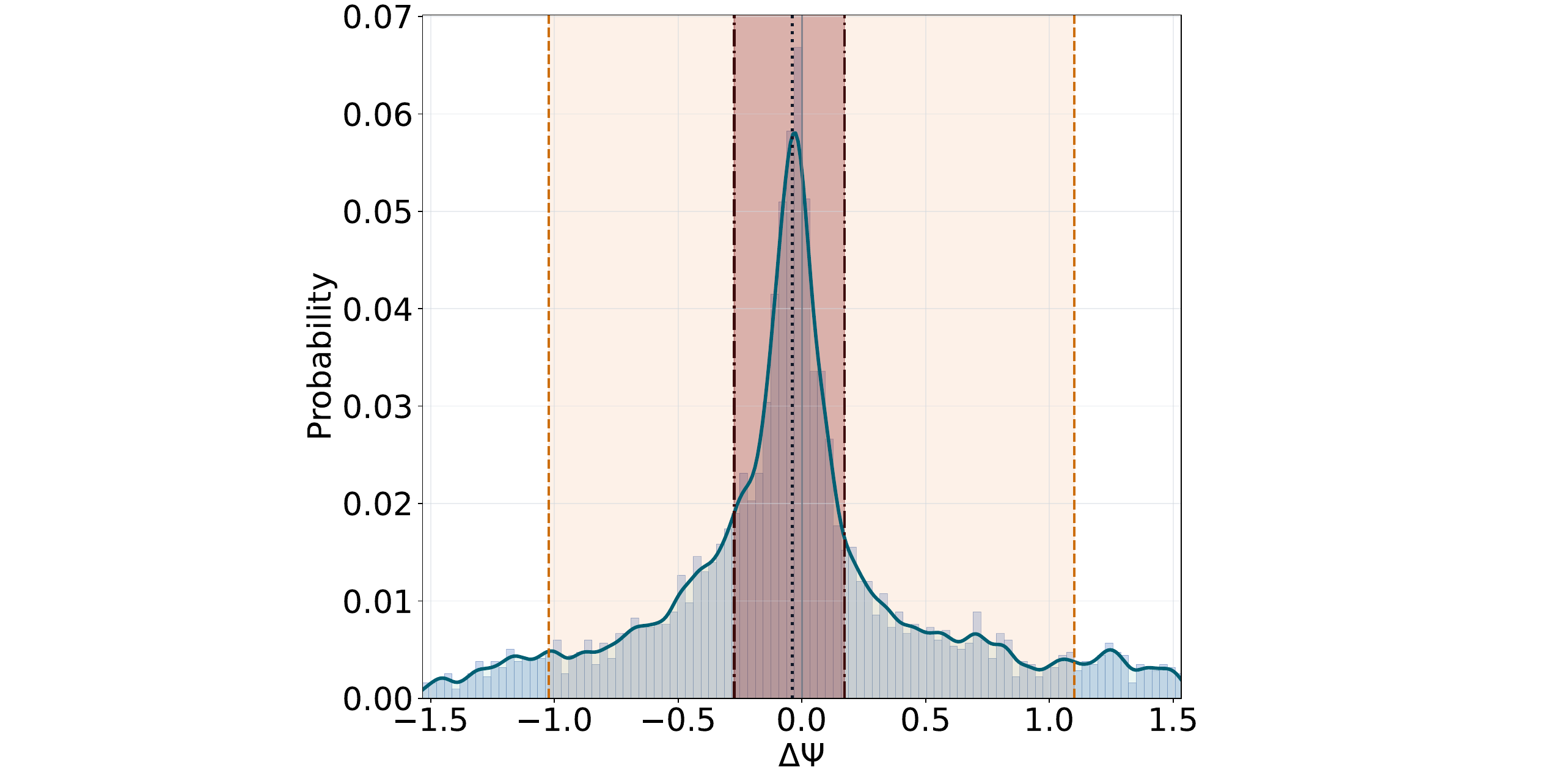}
\caption{Polarization-angle error.}
\end{subfigure}
\caption{\label{fig:extrinsic-errors}\raggedright Errors in the recovered extrinsic parameters for the confirmed pairs. The plotting conventions follow Fig.~\ref{fig:intrinsic-errors}; amplitude is shown as $\Delta\log_{10}\mathcal A$, and angles are in radians.}
\end{figure*}

\subsubsection{Extrinsic parameters}

Figure~\ref{fig:extrinsic-errors} and Table~\ref{tab:parameter-errors} show a modest upward bias in the recovered amplitude and an inclination error centered near zero, while the initial-phase and polarization errors are substantially broader.

The errors in the recovered extrinsic parameters are broader because different sky solutions can be accompanied by different amplitude, inclination, phase, and polarization values. This is especially clear for the two latitude-related maxima. They can produce nearly identical waveforms with different extrinsic parameters. A good waveform match therefore does not always identify a unique physical parameter vector.

\clearpage
\section{CONCLUSION}
\label{section:CONCLUSION}
Galactic DWDs form a dense foreground in the millihertz band. Resolving the strongest systems is important for DWD astrophysics and for searches for weaker sources in the same data.

We have developed a hierarchical search pipeline for one year of simulated TianQin data. The simulation contains stationary Gaussian instrumental noise, continuous observations, first-generation TDI, and detached DWDs. The pipeline combines the joint-$AE$ $\mathcal F$-statistic with an FFT-accelerated coarse search and a Nelder--Mead fine search. Heterodyne down-sampling, fast waveform generation, and a metric-based lattice reduce the computational cost. A four-level threshold hierarchy begins with a conservative search for strong sources and lowers $\mathcal F_{\mathrm{th}}$ from 200 to 25 as sources are subtracted and the residual PSD is updated. This design limits unnecessary follow-up in the early rounds while allowing later rounds to recover weaker signals that were initially masked by source confusion.

The simulated data contain about $2.6\times10^7$ Galactic DWDs in the $0$--$10\,\mathrm{mHz}$ band. The search returns 3445 candidates, of which 3157 form bidirectional-best pairs with $\mathrm{FF}>0.9$. The confirmation fraction is 91.6\%, equal to the catalog reliability used in this work. Among the 4150 detectable injections, 3081 are recovered. The recovery fraction is 74.2\%, equal to the one-to-one catalog completeness. The intrinsic parameters are recovered accurately. The errors in the recovered extrinsic parameters are broader because of the sky-position degeneracy, although the corresponding reconstructed waveforms can remain nearly identical.

The complete search takes about 160 minutes of wall time and 98.4 core-hours on a 56-core node. Its principal performance advantage is the simultaneous achievement of 91.6\% catalog reliability, 74.2\% unique-source completeness, broad $0$--$10\,\mathrm{mHz}$ coverage, and end-to-end completion within a few hours. The differing definitions and computing platforms used by previous studies preclude controlled one-to-one rankings, but the combination of high detection reliability, substantial injection recovery, and moderate computational cost demonstrates the effectiveness of the pipeline.

Several extensions are needed for more realistic analyses. The TianQin ``3+3'' observing scheme will introduce periodic gaps that can affect detection and parameter recovery. The source model should also include interacting binaries, such as AM CVn systems, whose mass transfer changes the frequency evolution. Finally, second-generation TDI is needed for a more realistic treatment of orbital effects and laser-frequency-noise suppression.

\begin{acknowledgments}
This work has been supported by the National Key
Research and Development Program of China (No.
2023YFC2206701). We would like to thank
Tian-Xiao Wang, Yu-Xuan Yin and Ya-Nan Li for helpful comments.
\end{acknowledgments}

\newpage

\bibliography{apssamp}

\end{document}